\documentclass[fleqn,usenatbib]{mnras}

\usepackage{newtxtext,newtxmath}

\usepackage[T1]{fontenc}

\DeclareRobustCommand{\VAN}[3]{#2}
\let\VANthebibliography\thebibliography
\def\thebibliography{\DeclareRobustCommand{\VAN}[3]{##3}\VANthebibliography}

\usepackage{graphicx}	
\usepackage{amsmath}	

\title[Anisotropic radiation escape from young star clusters]{Anisotropic escape of ultraviolet radiation from young star clusters in the local Universe}

\author[Cournoyer-Cloutier et al.]{
Claude Cournoyer-Cloutier,$^{1}$\thanks{E-mail: cournoyc@mpa-garching.mpg.de}
Sabrina M. Appel,$^{2}$\thanks{NSF Astronomy and Astrophysics Postdoctoral Fellow}
Donglin Wu,$^{3}$
Seok-Jun Chang,$^{1}$
Silvia Almada Monter$^{4}$
\\
$^{1}$Max Planck Institute for Astrophysics, Karl-Schwarzschild-Str. 1, 85748 Garching bei München, Germany\\
$^{2}$Department of Astrophysics, American Museum of Natural History, 200 Central Park West, New York, NY 10024-5102, USA \\
$^{3}$Department of Astronomy, Yale University, New Haven, CT 06511, USA \\
$^{4}$Royal Observatory Edinburgh, University of Edinburgh, Blackford Hill, Edinburgh, EH9 3HJ}

\date{Accepted XXX. Received YYY; in original form ZZZ}

\pubyear{\the\year{}}

\begin{document}
\label{firstpage}
\pagerange{\pageref{firstpage}--\pageref{lastpage}}
\maketitle

\begin{abstract}
The fraction of Lyman continuum and far-ultraviolet photons that escape cluster-forming regions is poorly constrained. Even in the local Universe, observations find escape fractions ranging from 0\% to 100\%, with large survey-to-survey and cluster-to-cluster variations.  Using \textsc{Torch} cluster formation simulations that couple magnetohydrodynamics to stellar dynamics, star formation, stellar evolution, and stellar feedback, we investigate the far-ultraviolet and Lyman continuum escape fractions of clusters with properties typical of the local Universe. We develop a ray-tracing scheme that follows the contributions of each massive star to the cluster’s escape fraction. We calculate the escape fraction for each line of sight and the sky-averaged escape fraction. We find that the escape fraction increases while the clusters are star-forming. Radiation first escapes through localised channels while most of the sky is opaque. At late times, this trend is inverted, leaving a few opaque regions while the sky-averaged escape fraction is high. We measure the anisotropy of the escaping radiation with several independent methods, based on the variation between lines of sight, the power spectrum of the escape fraction map, and the genus statistic comparing the number of optically-thick and optically-thin regions. We find that accounting for protostellar jet feedback increases the small-scale anisotropy of the radiation escape. When the radiative feedback budget is dominated by one source, the anisotropy is dominated by a dipole component. Differences in stochastic massive star formation and the location of individual massive stars within a cluster can result in a large cluster-to-cluster scatter in escape fractions. 
\end{abstract}




\section{Introduction}
Clustered star formation is a normal outcome of the star formation process. In the Milky Way~\citep{Lada2003} and elsewhere in the local Universe~\citep[][and references therein]{PortegiesZwart2010, Krumholz2019}, most stars form within embedded clusters. In environments with higher star formation rates, such as local starburst galaxies~\citep[e.g.,][]{Messa2018, Adamo2020b}, as well as in the high-redshift Universe~\citep[][]{Mowla2024, Abdurro'uf2026, Vanzella2026}, a larger fraction of stars form in clusters that will remain bound past their emergence from their parent giant molecular cloud (GMC). 

Massive and compact star clusters at high $z$ had already been proposed as contributors to cosmic reionisation prior to their observation with \textit{JWST}~\citep[e.g.,][]{Katz2014}. The importance of their contribution depends on the fraction $f_{\mathrm{esc}}$ of ultraviolet (UV) photons, and in particular of Lyman continuum (LyC, > 13.6 eV) photons, that escape not only the clusters but their host galaxies~\citep{Ma2021}. The viability of massive star clusters as contributors to reionisation further depends on how many of them formed prior to reionisation rather than around Cosmic Noon~\citep[$z\sim 2$, see discussion in][]{Forbes2018}. Recent observations of gravitationally-lensed compact and massive clusters at high $z$ with \textit{JWST} however confirm that such clusters did form earlier than or around the Epoch of Reionisation~\citep[$z\gtrsim6$, e.g.,][]{Claeyssens2023, Vanzella2023, Adamo2024}. \citet{Claeyssens2026} find that 15\% of observed lensed star clusters formed at $z \gtrsim 6$, with most of them forming between $z=1$ and $z=4$. Even the sample analysed by~\citet{Claeyssens2026}, which combines new observations and all high-$z$ clusters previously identified in the literature, only contains about 70 high-$z$ clusters and the clusters within the sample are either unresolved or marginally resolved. The small size and the resolution limitations of the available high-$z$ cluster samples makes deriving escape fractions challenging, both for single objects and at a population level. 

Previous studies have therefore turned their attention to the local Universe to probe radiation escape from young star clusters. The LEGUS~\citep{Calzetti2015} and PHANGS~(HST, \citeauthor{Lee2022}~\citeyear{Lee2022}; JWST, \citeauthor{Lee2023}~\citeyear{Lee2023}) surveys provide populations of young clusters for nearby star-forming dwarf and spiral galaxies~\citep[from LEGUS,][and from PHANGS, \citeauthor{Maschmann2024}~\citeyear{Maschmann2024}; \citeauthor{Thilker2025}~\citeyear{Thilker2025}]{Adamo2017, Cook2019}. Due to the shape of the cluster mass function~\citep[see, e.g.,][]{Krumholz2019, Adamo2020}, most of these clusters have masses around or below $10^4$~M$_{\odot}$, similar to clusters in the Milky Way. Such surveys offer a larger number of clusters for estimates than the high-$z$ surveys, and can be combined with spectroscopic surveys, such as PHANGS-MUSE~\citep{Emsellem2022} or SIGNALS~\citep{Rousseau-Nepton2019} to derive escape fractions. Many of these clusters have solar or near-solar metallicity, and so the composition of their stellar populations can be derived from spectroscopy with robust stellar atmosphere templates.  

Observational attempts at deriving escape fractions for those clusters have relied on a variety of techniques. A common approach is to calculate the ionising or far-UV (FUV) flux from the stellar population powering each H~\textsc{ii} region and compare it to the H$\alpha$ emission from the gas. The gas is then assumed to be in equilibrium, with matching ionisation and recombination rates, in order to derive the flux absorbed by the gas. The escape fraction is therefore calculated from the ratio of the H$\alpha$ emission from the gas and the estimated source photon production rate.
The properties of the stellar population -- such as its age, mass, and metallicity -- are obtained by comparing the observations to a stellar model library. The stellar population powering the H~\textsc{ii} region can be observed via spectroscopy~\citep[e.g.,][]{McLeod2019, McLeod2020, DellaBruna2021, DellaBruna2022} or narrow-band photometry~\citep[e.g.,][]{Teh2023, Scheuermann2026}. \citet{Niederhofer2016} attempted to derive the stellar parameters from broad-band photometry but their results were dominated by uncertainties in the identification of the correct stellar model from the library. Other attempts~\citep[e.g.,][]{Pellegrini2012, Zastrow2013} at deriving escape fractions observationally have relied on optical depth estimates. Because these approaches rely on estimates of the optical depth rather than direct measurements, the resultant escape fractions are very approximate. This technique typically adopts a set of three optical depths values: one for optically thin gas, one for optically thick gas, and an intermediate one for optically thick gas with optically thin escape channels. 

A frequent alternative is therefore to turn to simulations to calculate escape fractions from young star clusters. Based on GMC-scale simulations (10--100 pc), there have been several attempts at deriving FUV and LyC escape fractions from cluster-forming regions. There are two broad families of approaches. In the first, simulations are post-processed with a more sophisticated radiative transfer model than the one used in the original simulation. This can be used to add or modify physical assumptions, such as the dust-to-gas ratio~\citep{Kimm2019, He2020} or the stellar templates~\citep[e.g.,][for cosmological zoom-in simulations]{Ma2020}. Such an approach can also be taken to test indirect observables of LyC leaking, such as Ly$\alpha$ emission~\citep[][]{Kimm2019, Kimm2022}. This type of post-processing however results in a mismatch between the gas distribution in the simulation and the emergent radiation, as the evolution of the gas is driven by the physical assumptions used in the simulation rather than the ones used to derive escape fractions. The second family of approaches instead calculates escape fractions directly from the stellar fluxes used to evolve the radiation field in the simulations, either by using the fluxes stored at a given spatial location~\citep[][]{Howard2017, Howard2018a} or by recalculating the flux at a given location from the gas distribution~\citep[e.g.,][]{Kim2019, Kimm2022, He2020, Menon2025}. This approach limits the analysis to the radiation bands, dust-to-gas ratio, and stellar templates used in the simulations, but ensures consistency between the calculated fluxes and the gas distribution. 

Both the observations and simulations discussed above show large variations in escape fractions, ranging from $< 10\%$ to $>90\%$, and varying both within the same study and study-to-study. Although some of the variation can likely be accounted for by differences in methodology, observational variations within the same survey are also large. Some of the cluster-to-cluster variation may be genuine: because clusters sample the initial mass function (IMF) stochastically, clusters of the same mass may have different feedback budgets because they formed massive stars of different masses. The timing of the most massive star's formation, in addition to its mass, can change the evolution of the cluster-forming region~\citep{Lewis2023, Appel2026}. Simulations further report asymmetry in the escape fraction~\citep[e.g.,][]{Howard2017, Menon2025}, which may contribute to the scatter in the observations.

Previous studies have shown that several modes of pre-supernova (SN) feedback are important in driving GMC dispersal. In addition to ionisation, radiation pressure on dust~\citep{Howard2018, Menon2023} and stellar winds~\citep[][]{Rogers2013} contribute to heating and removing the gas, although the exact role played by winds in GMC-scale simulations appears to remain driven by resolution~\citep{Lancaster2024}. Protostellar jets have a large impact in setting the star formation rate~\citep{Federrath2015, Appel2022}, and may be especially important for embedded clusters with masses $\lesssim10^4$~M$_{\odot}$~\citep{Appel2026}. As such clusters represent the largest fraction, in numbers, of clusters in local Universe surveys, accounting for protostellar jets is critical in order to have a realistic gas geometry. A treatment of star formation and stellar evolution -- giving rise to a time-varying radiation budget -- are also essential. Finally, accurate stellar dynamics may also play a role: few-body interactions can eject massive stars from the cluster during cluster assembly~\citep[e.g.,][]{Cournoyer-Cloutier2024a} and massive stars moving to the edge of the simulation domain may affect the escape fraction. 

In this paper, we use already-published simulations~\citep{Cournoyer-Cloutier2024b, Appel2026} conducted with the coupled magnetohydrodynamics (MHD), collisional stellar dynamics, star formation, and stellar evolution code \textsc{Torch}~\citep{Wall2019, Wall2020}. The simulations cover initial conditions typical of the Milky Way and of the local star-forming spirals in the PHANGS and LEGUS samples. A sub-sample of the simulations include protostellar jets, while all of the simulations include ionising radiation, FUV radiation pressure and heating, as well as stellar winds. We calculate the escape fractions in the FUV and LyC bands directly from the simulation outputs, and investigate their time and spatial evolution. We present an overview of the simulations and our ray-tracing method in Section~\ref{sec:methods}. In Section~\ref{sec:results}, we test several methods to quantify the anisotropy of the escape fraction, and present the time evolution of the global and local measures of the escape fraction. We compare our results to observations and simulations, and discuss future directions in Section~\ref{sec:discussion}. We summarize our results in Section~\ref{sec:summary}. 

\section{Methods}\label{sec:methods}

\subsection{Cluster formation simulations}\label{subsec:torch_sims}

\begin{table}\label{tab:simulations}
    \centering
    \begin{tabular}{lcccc}
        Name & Cluster mass & Feedback & Jets & Paper \\
        \hline
        \texttt{M2} & 3.4 x 10$^{4}$ M$_{\odot}$ & $\geq 13$ M$_{\odot}$ & -- & C24 \\
        \texttt{M1} & 7.8 x 10$^{3}$ M$_{\odot}$ & $\geq 13$ M$_{\odot}$ & -- & C24 \\
        \texttt{M1-no-jets} & 9.6 x 10$^{3}$ M$_{\odot}$ & $\geq 7$ M$_{\odot}$ & -- & A26 \\
        \texttt{M1-jets} & 6.4 x 10$^{3}$ M$_{\odot}$ & $\geq 7$ M$_{\odot}$ & 1--7 M$_{\odot}$ & A26 \\
        \texttt{M0-no-jets-1} & 1.6 x 10$^{3}$ M$_{\odot}$ & $\geq 7$ M$_{\odot}$ & -- & A26\\
        \texttt{M0-no-jets-2} & 630 M$_{\odot}$ & $\geq 7$ M$_{\odot}$ & -- & A26\\
        \texttt{M0-jets-1} & 715 M$_{\odot}$ & $\geq 7$ M$_{\odot}$ & 1--7 M$_{\odot}$ & A26 \\
        \texttt{M0-jets-2} & 415 M$_{\odot}$ & $\geq 7$ M$_{\odot}$ & 1--7 M$_{\odot}$ & A26 \\
        \texttt{M0-jets-3} & 630 M$_{\odot}$ & $\geq 7$ M$_{\odot}$ & 1--7 M$_{\odot}$ & A26 \\
        \hline
    \end{tabular}
    \caption{Overview of the \textsc{Torch} simulations analysed in this work. \textit{Columns:} Simulation label, stellar mass formed in the cluster-forming region, mass threshold for radiative and wind feedback, mass threshold for protostellar jets, source paper. For the source papers, C24 denotes~\citet{Cournoyer-Cloutier2024b} while A26 denotes~\citet{Appel2026}. Note that the runs from~\citet{Appel2026} are labeled with the prefix \texttt{S} (instead of \texttt{M0}) in the source paper.}
    \label{tab:simulations}
\end{table}

\begin{figure*}
    \centering
    \includegraphics[width=\linewidth, clip=True, trim=1.5cm 5.5cm 0cm 5cm]{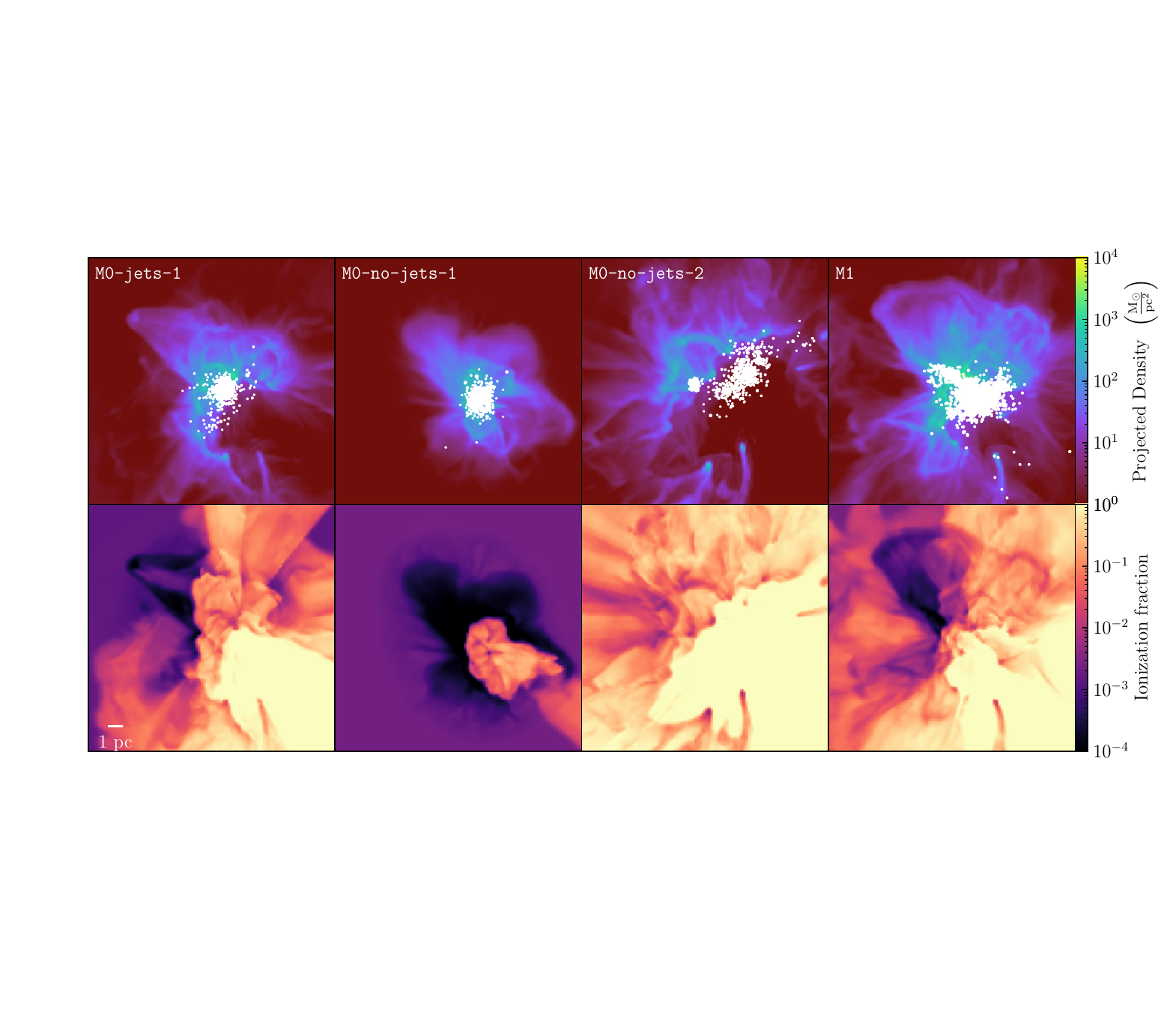}
    \caption{Projected gas density with stars overlaid in white (top) and density-weighted ionisation fraction (bottom) for the simulations \texttt{M0-jets-1}, \texttt{M0-no-jets-1}, \texttt{M0-no-jets-2}, and \texttt{M1}. The \texttt{M0} simulations have an initial cloud mass of 5 x 10$^{3}$ and \texttt{M1} has an initial cloud mass of 2 x 10$^{4}$ M$_{\odot}$. The simulations are shown at the same fraction of their cloud's initial free-fall time: \texttt{M1} is shown at 2.5 Myr while the \texttt{M0} simulations are shown at 5.0 Myr. \texttt{M0-jets-1} includes protostellar jet feedback, and a massive star formed early in \texttt{M0-no-jets-2}.}
    \label{fig:sims}
\end{figure*}

The simulations analysed in this work were conducted with \textsc{Torch}~\citep{Wall2019, Wall2020}, which uses the \textsc{Amuse} framework~\citep{PortegiesZwart2009, Pelupessy2013, PortegiesZwart2013, PortegiesZwart2019} to couple MHD and star formation in~\textsc{Flash}~\citep{Fryxell2000, Dubey2014} to stellar dynamics and stellar evolution. The simulations were first presented in~\citet{Cournoyer-Cloutier2024b} and~\citet{Appel2026}. We refer the interested reader to those papers for further details on the simulations, and describe below the points relevant to our present analysis.
We summarize the key differences between the simulations we use in our analysis in Table~\ref{tab:simulations}. All the run names are constructed from the cloud mass, such that \texttt{M0}, \texttt{M1}, \texttt{M2} correspond respectively to 5 x 10$^3$, 2 x 10$^4$ and 8 x 10$^4$ M$_{\odot}$~\citep[following][]{Cournoyer-Cloutier2024b}. For the runs from~\citet{Appel2026}, the second part of the name denotes whether they include protostellar jets. If more than one simulation was run with the same parameters and initial conditions, a number is added at the end of the name to uniquely identify each run. The runs were selected to construct a sample of runs reaching or approaching gas expulsion, to follow the time evolution of the anisotropic removal of the gas by feedback. For the runs with protostellar jets, we limited our sample to runs with the default jet parameters as described in~\citet{Appel2026}. We have several simulations for the lower-mass cloud and note that both \texttt{M0-jets-2} and \texttt{M0-no-jets-2} form a massive ($\sim 60$ M$_{\odot}$) star early in the simulation, which significantly affects its subsequent evolution. The gas density and ionisation fraction for a subset of the simulations is shown in Figure~\ref{fig:sims} to illustrate the differences between the evolution of the cluster-forming regions in the simulations with different feedback budgets. 

The two suites of simulations were run with the same initial turbulent cloud (scaled down in mass as needed), using the same random seed for the turbulence. 
The domain size has a size of (17.5 pc)$^3$, the initial radius of the cloud is $R=7$ pc, and the spatial resolution at the highest level of refinement is 0.137 pc. Star particles are spawned from sink particles, which in turn form in regions where the gas is locally bound, converging, and exceeds a Jeans length-based density criterion~\citep[][also see~\citeauthor{Wall2019}~\citeyear{Wall2019} for the implementation in \textsc{Torch}]{Federrath2010}. The sinks have an accretion radius of 0.342~pc, and form when the density within this accretion radius exceeds 6.33~x~10$^{-21}$~g~cm$^{-3}$. Upon sink formation, a list of stars to be formed is sampled from a~\citet{Kroupa2001} IMF with an upper mass limit of 150 M$_{\odot}$. The sampling also includes binaries for \texttt{M1} and \texttt{M2}, following the algorithm from~\citet[][]{Cournoyer-Cloutier2021}. When jets are included, the sink particle must accrete mass equivalent to both the zero-age main sequence mass of the star particle and the total mass injected by the jet before the star particle is spawned. The initial virial parameter of the cloud is $\alpha=2T/|U|=0.5$ and there is an initial magnetic field of 3~$\mu$G in the $z$ direction. 

There are differences in the treatment of stellar dynamics between the simulations, due to the inclusion of binaries in~\citet{Cournoyer-Cloutier2024b}. In \texttt{M1} and \texttt{M2}, stellar dynamics were handled by the hybrid $N$-body and tree code \textsc{PeTar}~\citep[][see~\citeauthor{Polak2024a}~\citeyear{Polak2024a} for the implementation in \textsc{Torch}]{Wang2020b}, which includes slow-down algorithmic regularization for short-period binaries~\citep{Wang2020a}. To lower the load due to the high primordial binary fraction in the simulations, we set the lower mass limit to the IMF to 0.4~M$_{\odot}$. The feedback mass threshold is raised correspondingly to minimize the overestimate of the fraction of feedback stars (see below). In \citet{Appel2026}, there are no primordial binaries. Stellar dynamics were handled with the direct $N$-body code \textsc{Ph4}~\citep{McMillan2012} with a gravitational softening radius of 15 R$_{\odot}$. The lower stellar mass limit is fixed to 0.08~M$_{\odot}$. 

Stellar evolution is calculated in \textsc{SeBa}~\citep{PortegiesZwart1996, Toonen2012} using its single-star stellar evolution mode; although binary evolution is now implemented in \textsc{Torch}~\citep{Cournoyer-Cloutier2025}, both suites of simulations analysed here were run prior to this improvement to the feedback model. All stars more massive than the stellar feedback mass threshold (7~M$_{\odot}$ for~\citeauthor{Appel2026}~\citeyear{Appel2026}, 13~M$_{\odot}$ for~\citeauthor{Cournoyer-Cloutier2024b}~\citeyear{Cournoyer-Cloutier2024b}) inject radiative and momentum feedback in the simulations in the form of winds, UV radiation pressure, and ionisation. The runs with the \texttt{jets} label further include protostellar jets for stars with masses between 1~M$_{\odot}$ and 7~M$_{\odot}$. The jets inject one third of a star's zero-age main sequence mass over the first 100 kyr of its lifetime. 

Ray-tracing is handled by \textsc{Fervent}~\citep{Baczynski2015}. We use FUV (5.6--13.6 eV) and LyC (> 13.6 eV) bands. For each band and each source, we use the average photon energy for the source within that band. The photon energies are derived based on the temperature, mass, and radius from the stellar evolution code. For stars with temperatures and surface gravities within the limits of the \textsc{Ostar} grid~\citep{Lanz2003}, the photon energy and number of ionising photons for the LyC band are taken from the \textsc{Ostar} spectra at solar metallicity. For stars that lie outside of this grid, the blackbody spectrum is used to derive the number and average energy of the LyC photons. The blackbody model is used to derive the number and average energy of FUV photons for all sources. The cross-section for atomic gas is set to
\begin{equation}\label{eq:energy-dep-ds}
    \sigma_{\mathrm{HI}} = 6.3\, \mathrm{x} \, 10^{-18} \, \mathrm{cm}^{2}  \, \Bigg(\frac{13.6 \, \mathrm{eV}}{E_{\mathrm{LyC}}}\Bigg)^3
\end{equation}
where $E_{\mathrm{LyC}}$ is the average energy of the ionising photons for a given source. The dust cross-section is set to 10$^{-21}$~cm$^2$~\citep{Draine2003} which assumes a corresponding dust-to-gas ratio of 1\%, hard-coded in \textsc{Torch} and intended to match the hard-coded solar metallicity of the gas. Dust is sputtered at temperatures above 3~x~10$^5$ K. Neither the dust-to-gas ratio nor the sputtering temperature is varied post-processing: the values used in the analysis correspond to the values used to evolve the gas in the simulation. All UV photons interact with the dust, while only the LyC photons interact with the gas.

\subsection{Escape fraction calculations}
\subsubsection{Ray-tracing method}

\begin{figure}
    \centering
    \includegraphics[width=\linewidth]{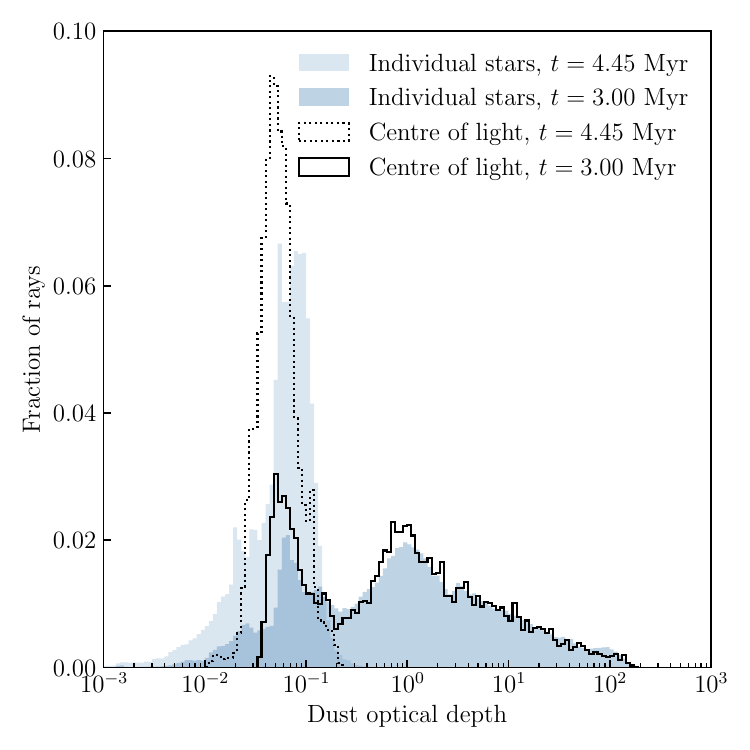}
    \caption{Distributions of dust optical depths between the source and each face of the \textsc{HEALPix} polyhedron, shown for \texttt{M1} at $t=3.00$ Myr and at $t=4.45$ Myr (the end of the simulation). We compare the distribution obtained from individual sources to that obtained by assuming all the radiation comes from the centre of light of the domain. The gas mass left in the simulation domain is respectively 7093.23 and 97.21 M$_{\odot}$ for the two times considered. The distributions are in good agreement in the optically thick regime, but differ in the optically thin regime.}
    \label{fig:tau_dust_corr}
\end{figure}

We calculate the escape fractions for FUV and LyC radiation using the cross-sections for dust and neutral hydrogen as described in Section~\ref{subsec:torch_sims}. We define a surface at the initial radius of the cloud, 7 pc from the centre of domain, over which we calculate the escape fractions. The surface is generated using  \textsc{HEALPix}\footnote{\url{http://healpix.sourceforge.net}}~\citep{healpix} via \textsc{healpy}~\citep{healpy} with a resolution of $N_{\mathrm{side}} = 32$, resulting in $12 \, N_{\mathrm{side}}^2 = 12,288$ polyhedron faces. \textsc{HEALPix} provides by design equal-area faces (also called \textit{pixels}) to represent a spherical surface. Each resultant face has a size of approximately 0.05~pc$^2$. 

For each source and each face of the polyhedron over which we calculate the fluxes, we calculate the optical depth for radiation pressure on the dust and for photoionisation. We use the ray routine in \textsc{YT}~\citep{yt} to calculate the mass column density between the source of radiation and the location at which the escape fraction is measured, and then multiply it with the gas or dust opacity. This can be described as
\begin{equation}\label{eq:tau_dust}
    \tau_{\mathrm{dust}} = \sigma_{\mathrm{dust}} \int_{\mathrm{source}}^{\mathrm{face}}  n_{\mathrm{H}} \, \mathrm{d}\ell
\end{equation}
for dust absorption, where $\sigma_{\mathrm{dust}}$ is the dust cross-section and $n_{\mathrm{H}}$ is the number density of hydrogen. For photoionisation, the optical depth is calculated from
\begin{equation}\label{eq:tau_hi}
    \tau_{\mathrm{HI}} = \sigma_{\mathrm{HI}} 
    \int_{\mathrm{source}}^{\mathrm{face}}  n_{\mathrm{HI}} \, \mathrm{d}\ell
\end{equation}
where $\sigma_{\mathrm{HI}}$ is the cross-section for HI photoionisation, $n_{\mathrm{HI}}$ is the neutral hydrogen number density of the gas. Because we calculate the escape fraction from each source, we utilize the energy-dependent atomic gas cross-section presented in Equation~\ref{eq:energy-dep-ds}. This calculation yields one optical depth per radiation band for each source-face pair.  
For interactions with dust, the optical depth is calculated using only the cells with temperatures below 3 x 10$^{5}$ K, in which dust is present in our model. For interactions with atomic hydrogen, we take
\begin{equation}
    n_{\mathrm{HI}} = n_{\mathrm{gas}}x_{\mathrm{HI}}
\end{equation}
where $x_{\mathrm{HI}}$ is the mass fraction of atomic hydrogen in a cell. 
These optical depths can then be used to describe what fraction of the radiation emitted by the source in the direction of the face will escape the cluster-forming region. This can be expressed as
\begin{equation}\label{eq:fuv-fesc}
    f_{\mathrm{esc}}^{\mathrm{FUV}} = e^{-\tau_{\mathrm{dust}}}
\end{equation}
for the FUV band, which is only affected by dust, and as 
\begin{equation}\label{eq:lyc-fesc}
    f_{\mathrm{esc}}^{\mathrm{LyC}} = e^{-(\tau_{\mathrm{dust}} + \tau_{\mathrm{HI}})}
\end{equation}
for the LyC band, following Equations~\ref{eq:tau_dust} and~\ref{eq:tau_hi}. Note that $\tau_{\mathrm{HI}}$ depends strongly on photon energy. Because we consider grey radiation in two bands (FUV and LyC) for each source, we calculate $\tau_{\mathrm{HI}}$ using a cross-section based on the average LyC photon energy of each individual source.

In Figure~\ref{fig:tau_dust_corr}, we compare the optical depths obtained using each individual source--face pair to the ones obtained from assuming all radiation comes from the centre of light of the domain~\citep[as done in previous studies using \textsc{Flash}, see e.g.][]{Howard2018, Menon2023}. The comparison is done for \texttt{M1} at $t=3.0$~Myr (when the stellar and gas mass are similar) and at $t=4.45$~Myr (at the end of the simulation). Although the distributions agree well in the optically thick regime, this is not the case in the optically thin regime. When considering the positions of individual sources, the distribution of optical depths below $\tau_{\mathrm{dust}} = 0.2$ is very different from the one derived assuming one source of radiation. The peak of the distribution is shifted to slightly higher optical depths but the low optical depth tail reaches values on the order of one dex smaller than with the simple centre of light assumption. Even at late times, the calculated escape fractions never reach 100\% for any face when assuming that the radiation comes from the centre of light. 

\subsubsection{Sky maps and global values}\label{subsec:geo_correction}

\begin{figure}
    \centering
    \includegraphics[width=0.7\linewidth, clip=True, trim=5cm 4cm 5cm 3cm]{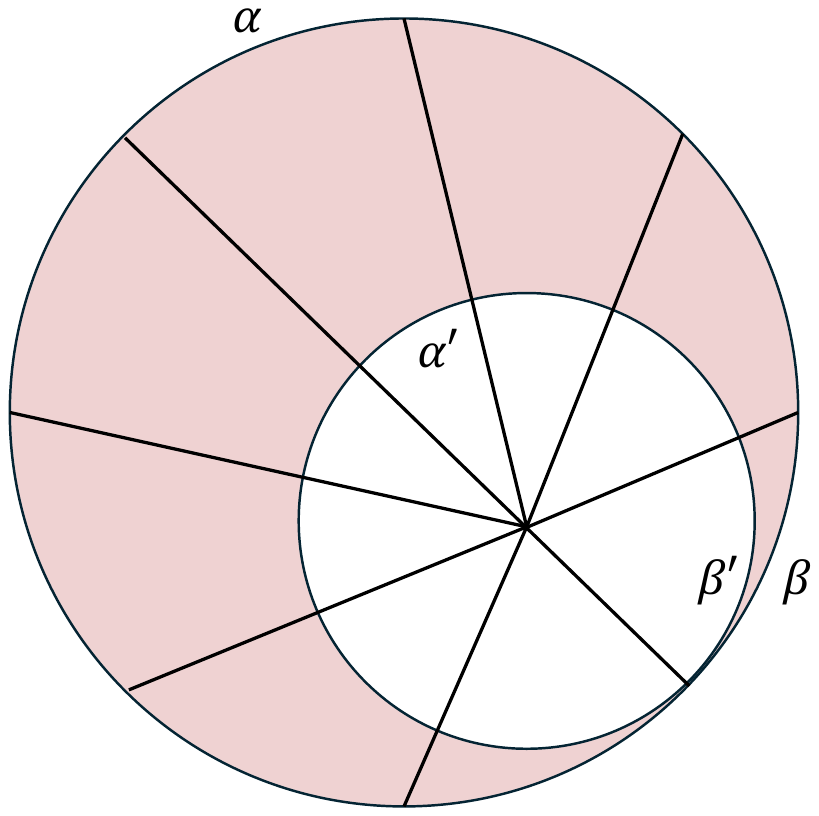}
    \includegraphics[width=\linewidth]{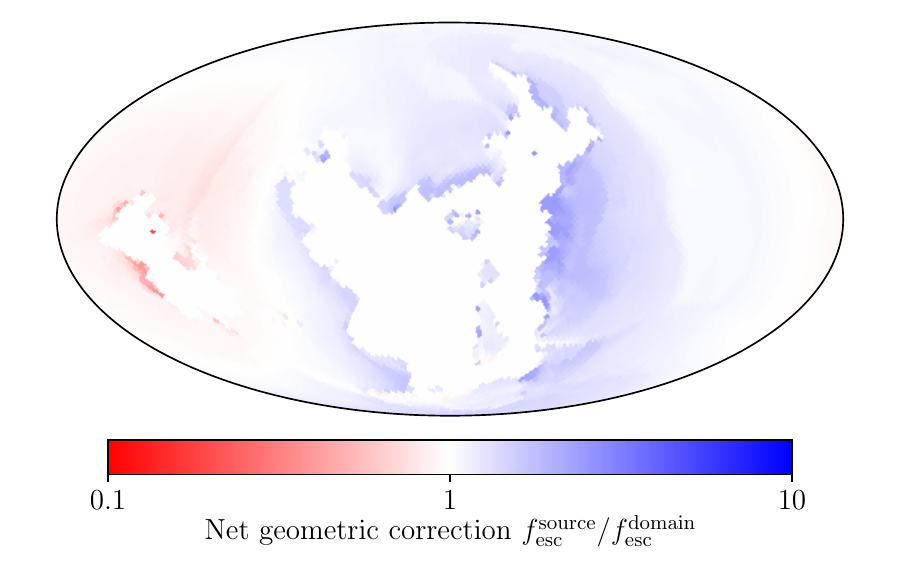}
    \includegraphics[width=\linewidth]{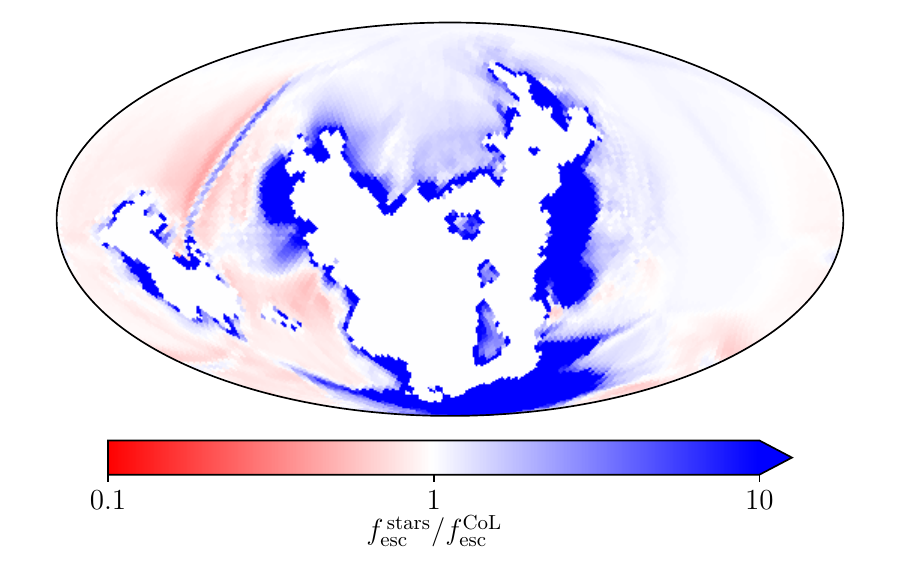}
    \caption{Motivation to apply a geometric correction to off-centre sources (top), net geometric correction (middle) and comparison of the escape fraction when assuming that radiation is emitted by individual stars versus by the centre of light (bottom). The sky maps are shown for \texttt{M1} at $t=3.0$~Myr. The strongest corrections are near the boundary between opaque regions and regions with at least partial escape of radiation, as shown by comparison with Figure~\ref{fig:skymaps}.}
    \label{fig:geo_corr_schematics}
\end{figure}

To obtain the escape fraction sky maps and calculate the escape fraction per polyhedron face, the results of Equations~\ref{eq:fuv-fesc} and~\ref{eq:lyc-fesc} are then flux-weighted and a geometric correction is applied to account for the offset between the source positions and the domain centre. This geometric correction, illustrated in Figure~\ref{fig:geo_corr_schematics}, accounts for the offset between the domain-centered sphere or polyhedron, and the source-centered sphere from which radiation is emitted.  For an off-centre source, rays that have equal angular separations on the domain-centered sphere will not have equal separations on the source-centered sphere. The contributions to the far side of the domain-centered sphere are overestimated if the rays are cast to the centres of the \textsc{HEALPix} polyhedron faces. For the example shown in Figure~\ref{fig:geo_corr_schematics}, the white circle is centered on the off-centre source and the pink circle is domain-centered. The rays, denoted by the black lines connecting the domain-centered and source-centered circles, are cast at equal distances on the domain-centered circle, mimicking the behaviour of the equal-area \textsc{HEALPix} pixels. Although the angles on the domain-centered sphere $\alpha$ and $\beta$ are equal, on the source-centered sphere, $\alpha ' < \beta '$. For each source, we therefore construct a multiplicative geometric correction by comparing the surface area of the \textsc{HEALPix} face to the area obtained from a Voronoi tesselation~\citep[done via the \textsc{SciPy} package \texttt{SphericalVoronoi,}][]{scipy} for a source-centered sphere of the same radius.

We treat the geometric correction as a weight (per source-face pair) when calculating the sky map of the escape fraction. The total escape fraction for a face $i$ is therefore calculated from 
\begin{equation}
    f_{\mathrm{esc}}^i = \sum_s e^{-\tau_{i, s}} \frac{L_{s}}{L} \frac{A_{i, s}^{\mathrm{source}}}{A^{\mathrm{domain}}} 
\end{equation}
where $s$ denotes a source, $L_{\mathrm{s}}/L$ is the fraction of the luminosity in a band provided by the source, and $A_{i, s}^{\mathrm{source}}/A^{\mathrm{domain}}$ is the geometric correction for a given source-face pair. After applying the geometric correction to each face-source pair and weighting their contributions by the source luminosity, we impose a maximum escape fraction per pixel of 100\%. This is done to avoid reporting local escape fractions above unity for transparent pixels close to bright, off-centre sources.

\section{Results}\label{sec:results}

\subsection{Global evolution}\label{subsec:m1-example}

\begin{figure*}
\centering
\begin{minipage}{.325\textwidth}
  \centering
  \includegraphics[width=\linewidth, clip=True, trim=0cm 2.5cm 0cm 0cm]{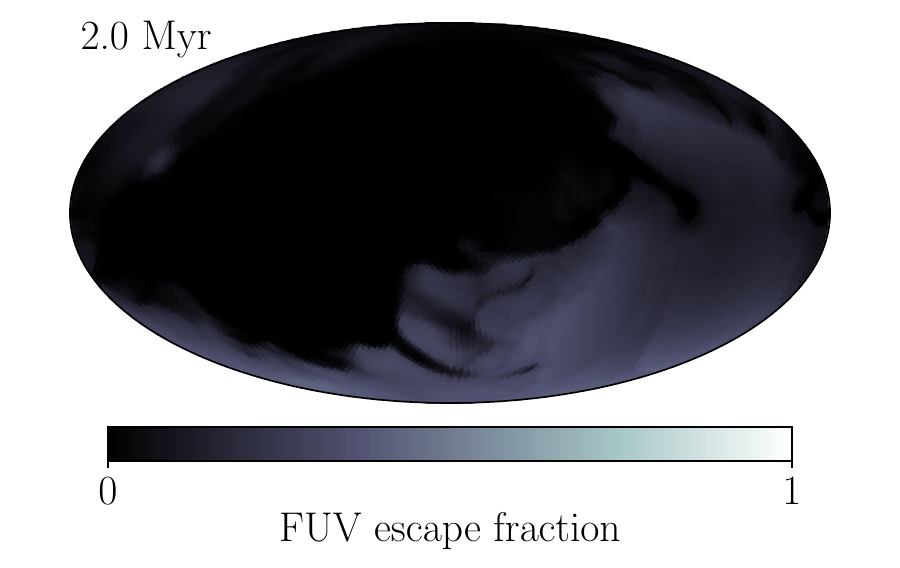}
  \includegraphics[width=\linewidth, clip=True, trim=0cm 2.5cm 0cm 0cm]{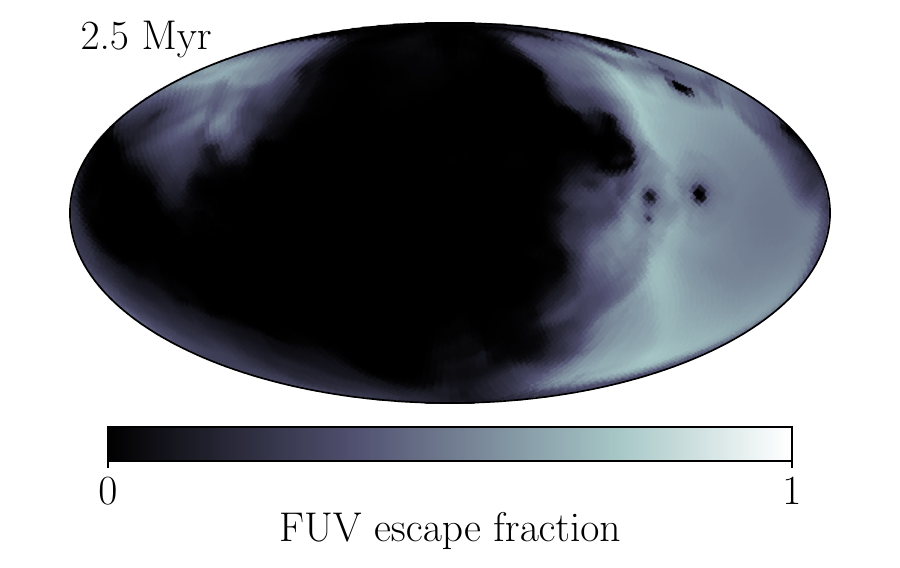}
  \includegraphics[width=\linewidth, clip=True, trim=0cm 2.5cm 0cm 0cm]{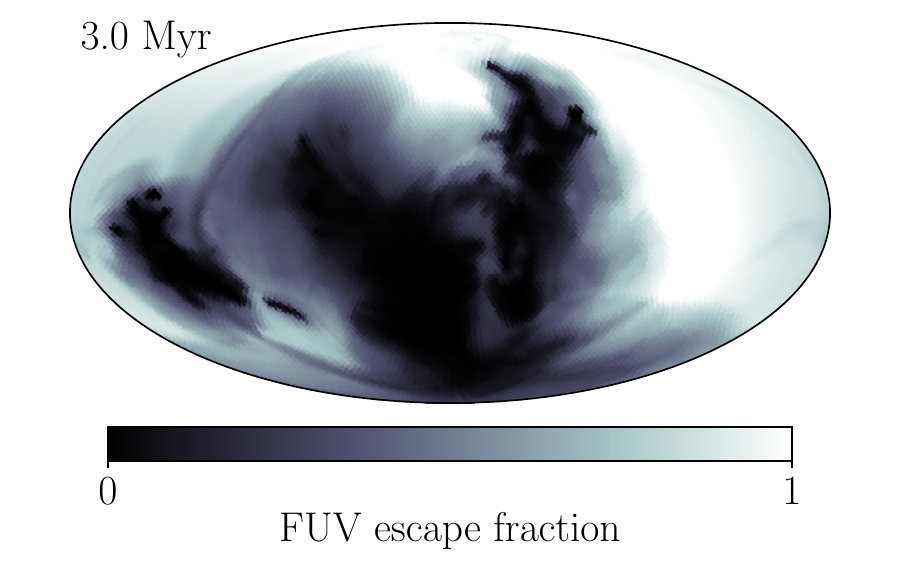}
  \includegraphics[width=\linewidth, clip=True, trim=0cm 2.5cm 0cm 0cm]{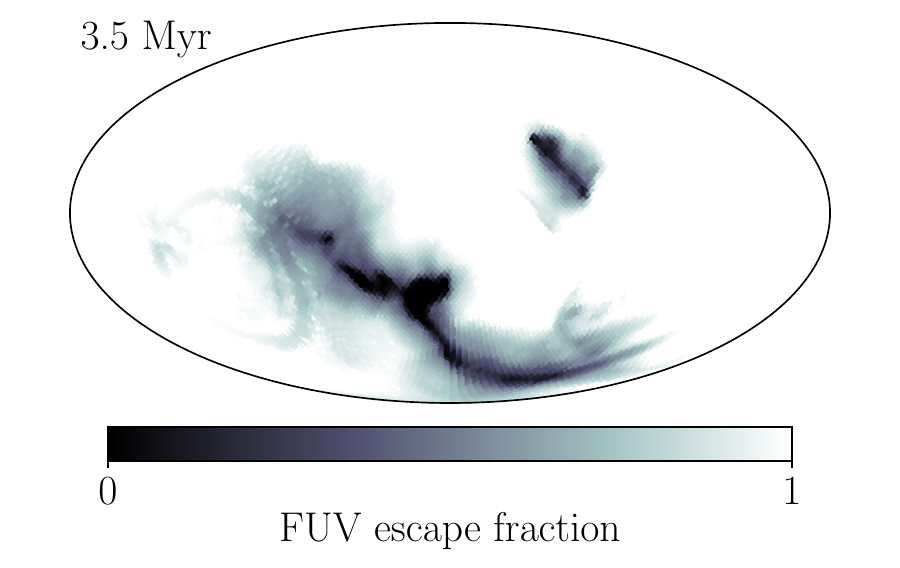}
  \includegraphics[width=\linewidth, clip=True, trim=0cm 0cm 0cm 0cm]{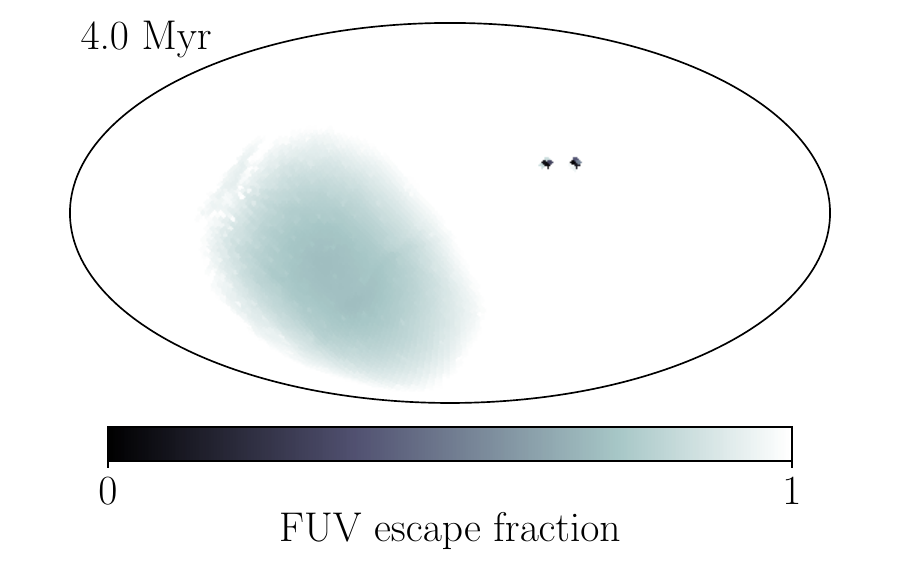}
\end{minipage}%
\begin{minipage}{.325\textwidth}
  \centering
  \includegraphics[width=\linewidth, clip=True, trim=0cm 2.5cm 0cm 0cm]{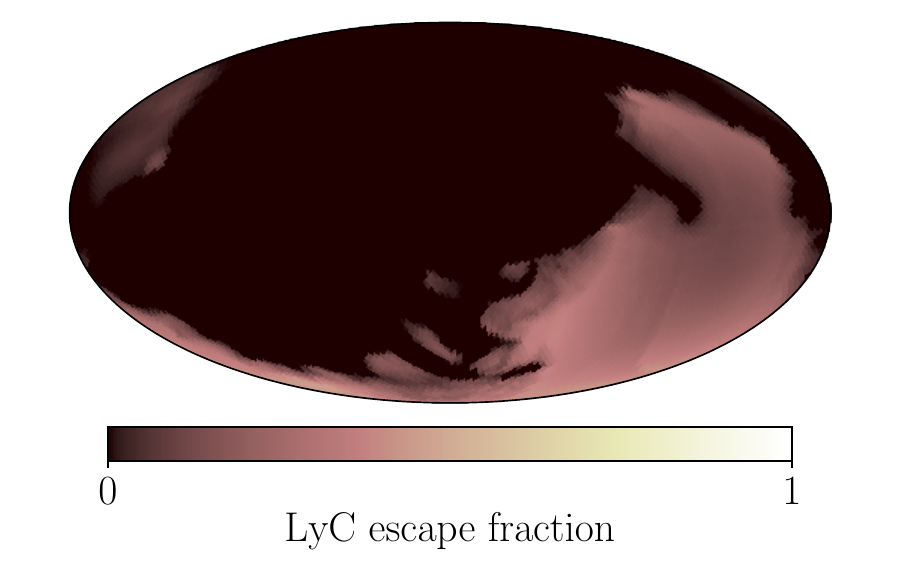}
  \includegraphics[width=\linewidth, clip=True, trim=0cm 2.5cm 0cm 0cm]{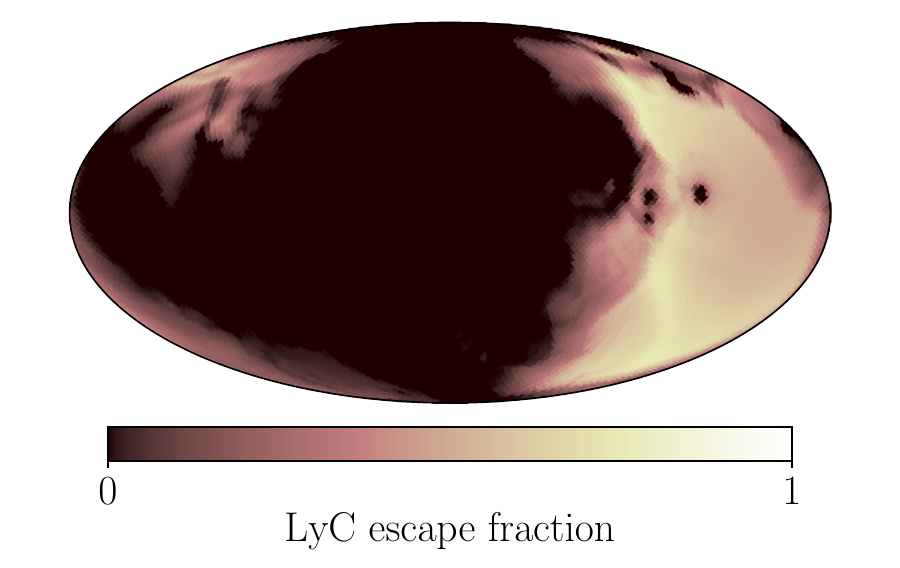}
  \includegraphics[width=\linewidth, clip=True, trim=0cm 2.5cm 0cm 0cm]{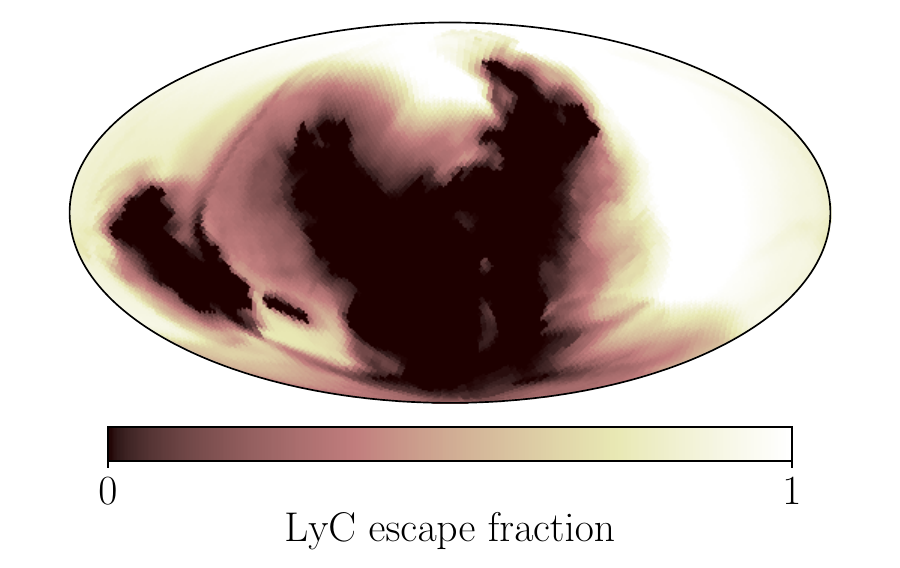}
  \includegraphics[width=\linewidth, clip=True, trim=0cm 2.5cm 0cm 0cm]{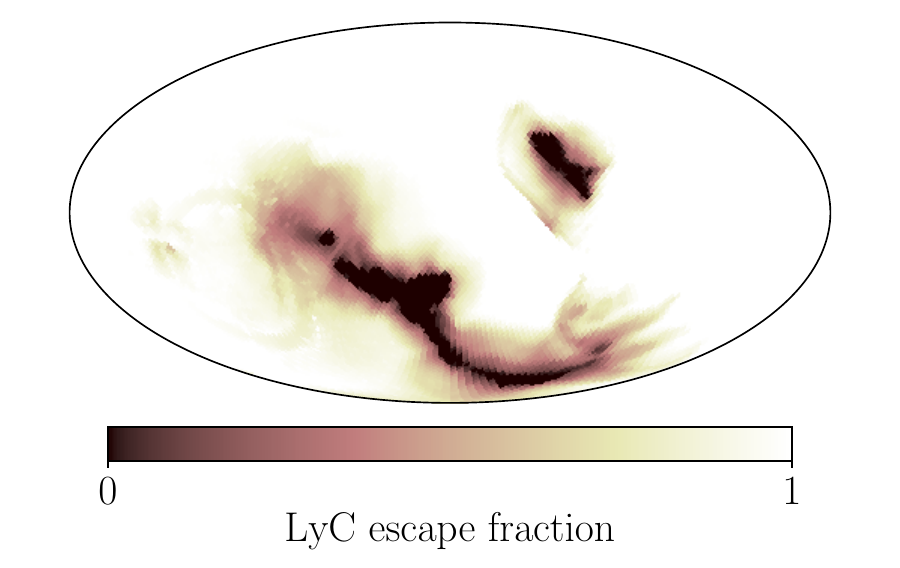}
  \includegraphics[width=\linewidth, clip=True, trim=0cm 0cm 0cm 0cm]{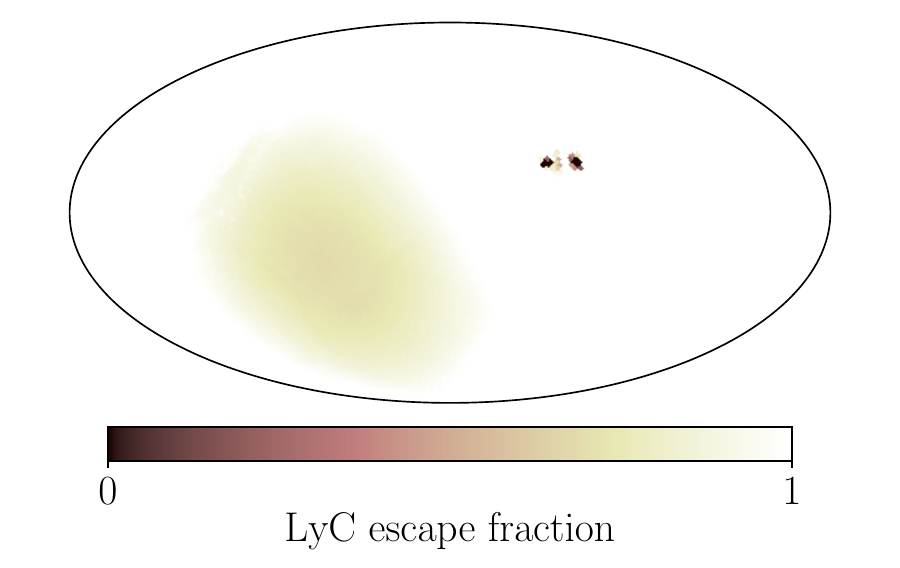}
\end{minipage}
\begin{minipage}{.33\textwidth}
  \centering
  \includegraphics[width=\linewidth, clip=True, trim=0cm 2.6cm 0cm 0cm]{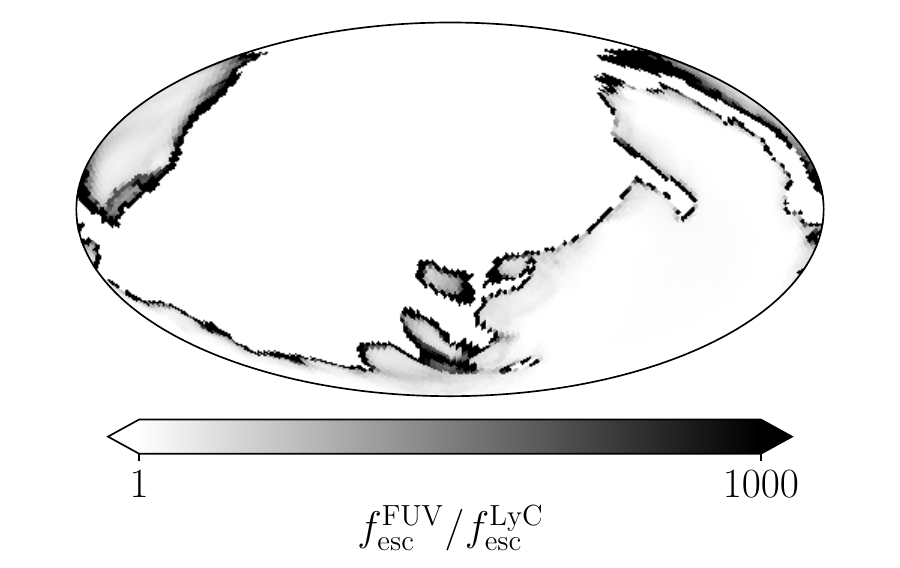}
  \includegraphics[width=\linewidth, clip=True, trim=0cm 2.6cm 0cm 0cm]{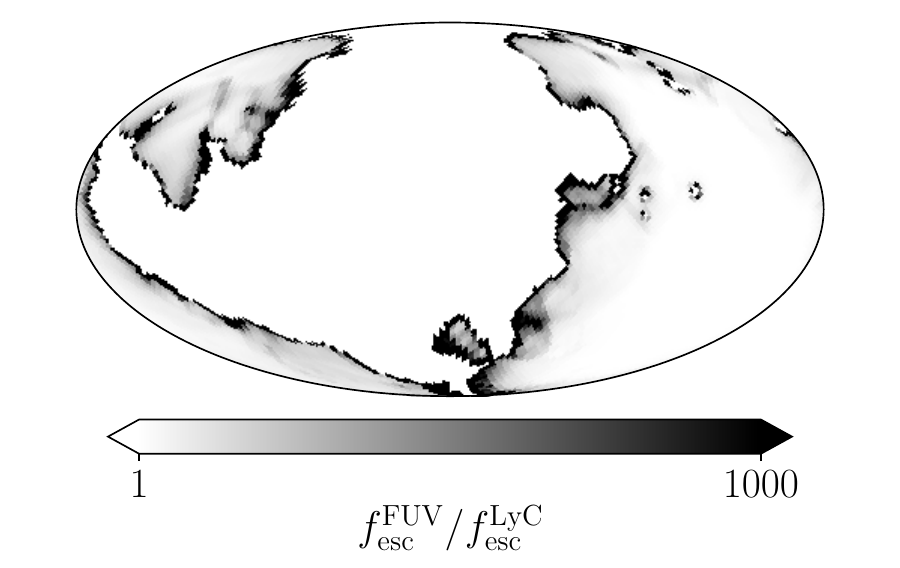}
  \includegraphics[width=\linewidth, clip=True, trim=0cm 2.6cm 0cm 0cm]{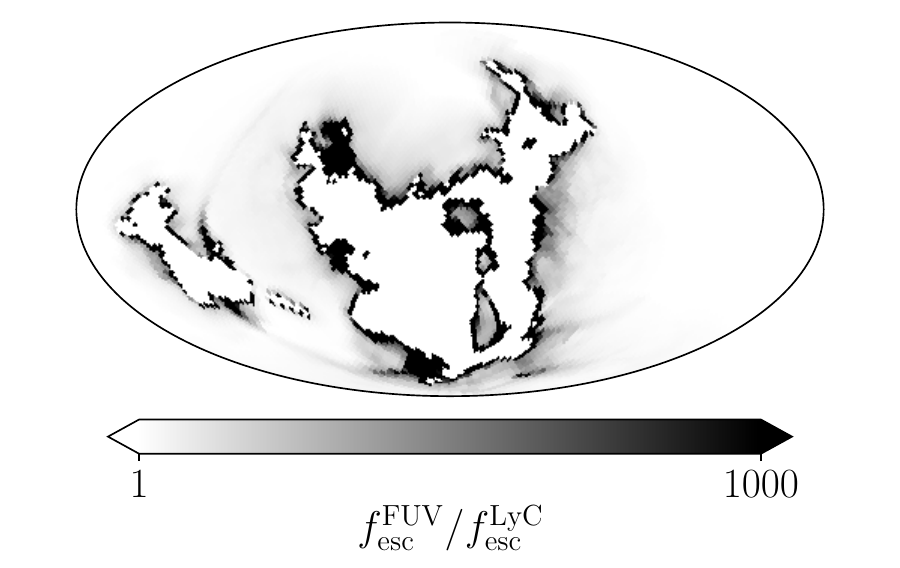}
  \includegraphics[width=\linewidth, clip=True, trim=0cm 2.6cm 0cm 0cm]{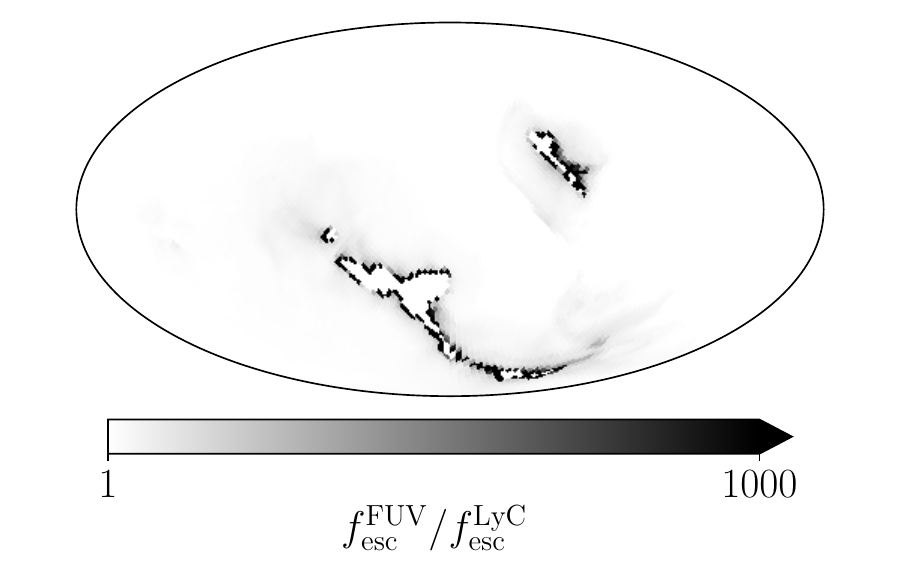}
  \includegraphics[width=\linewidth, clip=True, trim=0cm 0cm 0cm 0cm]{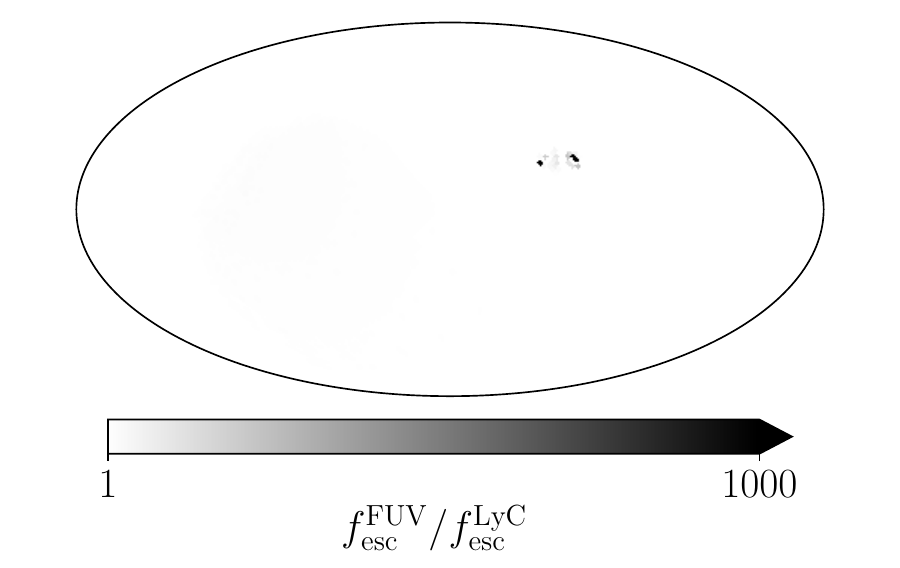}
\end{minipage}
\caption{Mollweide projections of the FUV (left) and LyC (centre) escape fractions for \texttt{M1}, calculated 7 pc from the centre of the cloud, and their ratio (right), at 0.5 Myr intervals. The distributions of escape fractions are visibly anisotropic, with distinct regions that are opaque and transparent to radiation. There are more lines of sight that are fully opaque to LyC radiation than to FUV radiation, due to the interaction of LyC with the neutral gas. The regions where neutral gas dominates the opacity (corresponding to the black regions the right column) occur at the boundaries of the fully opaque regions.}
\label{fig:skymaps}
\end{figure*}

\begin{figure}
    \centering
    \includegraphics[width=\linewidth]{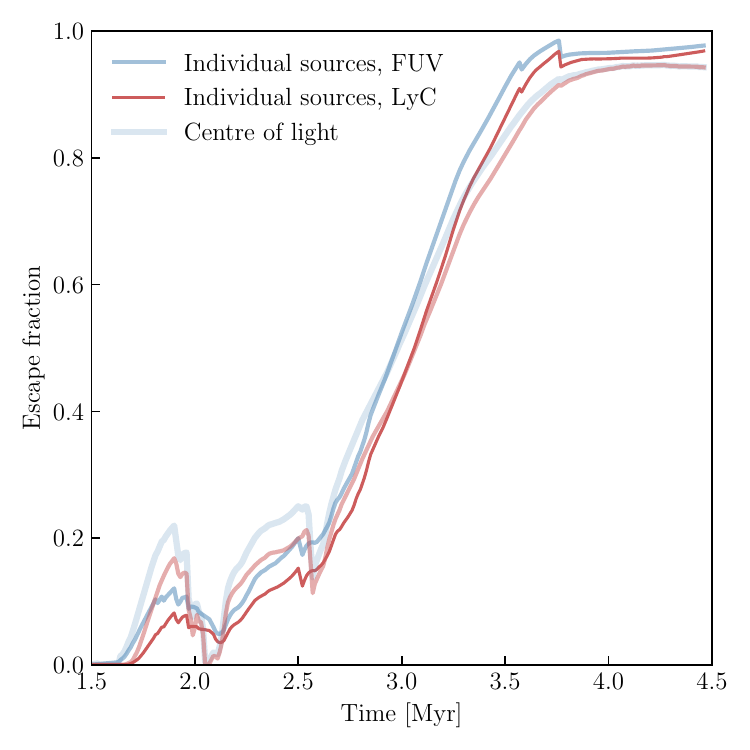}
    \caption{Time evolution of the sky-averaged FUV (blue) and LyC (red) escape fractions in the \texttt{M1} simulation. The solid lines show the escape fraction calculated from individual sources with our geometric correction, while the fainter lines show the escape fractions calculated from the centre of light.}
    \label{fig:fEsc-time-M1}
\end{figure}

All simulations presented in this work follow the same general evolution. After the onset of massive star formation, the escape fraction first increases through one or multiple channels. When radiation first begins to escape the star-forming cloud, it does so through optically thick channels. As the global escape fraction increases, the escape channels grow in size. An example for \texttt{M1} is presented in Figure~\ref{fig:skymaps} and described in greater detail below. 
This simulated cluster-forming region forms 7.8 x 10$^3$ M$_{\odot}$ in stars from a cloud with initial mass  2 x 10$^4$ M$_{\odot}$. Throughout the simulation, it converts into stars or ejects from the simulation domain 99.5\% of its original gas content, allowing us to follow the full evolution of the escape fraction. Because it is our most massive cluster-forming region that reaches gas expulsion, we use it as an example throughout the paper.
The time evolution of the sky-averaged escape fraction is presented in Figure~\ref{fig:fEsc-time-M1}. We consider the sky-averaged escape fraction to be the global escape fraction from a cluster-forming region, and use both terms interchangeably.

The Mollweide projections of the escape fractions, shown in Figure~\ref{fig:skymaps}, allow us to gain intuition into both the evolution of the global escape fraction and the evolution of its geometry. In the top row, 2.0~Myr after the start of the simulation, the escape channel covers a large area but has an escape fraction $\lesssim 50\%$ over that escape channel. As the area of the escape channel grows, the peak escape fraction within the channel also grows. The edges of the escape channel have an irregular shape, arising from the distribution of sources and the turbulence of the gas. The escape fraction along those edges is lower than towards the centre of the escape channel. Because the LyC radiation interacts with atomic hydrogen in addition to dust, while the FUV radiation interacts with dust only, the escape channels are larger for FUV than for LyC radiation. A clear example is in the top sky map, where the bottom centre region allows some FUV radiation to escape but is opaque to LyC radiation. This is also reflected in the ratio map in the right column, where the local FUV escape fraction is larger than the local LyC escape fraction. The largest ratios appear at the edges of the fully opaque regions, where contributions from the neutral hydrogen make the gas more opaque to LyC than FUV. A possible explanation is that this gas, on the edge of a feedback bubble, is hot enough to sputter dust while not yet being fully ionised.

As the escape fraction increases, first in the third row then more pronouncedly in the fourth row, the regions that remain opaque become isolated islands of irregular shape, while most of the lines of sight have high escape fractions. In the third row, which also corresponds to the gas distribution used to calculate the optical depths in Figure~\ref{fig:tau_dust_corr}, the simulation has a remaining gas mass of roughly 7.1 x 10$^3$ M$_{\odot}$ ($\sim$35\% of its initial gas mass) and is still star-forming~\citep{Cournoyer-Cloutier2024b}. Despite the large areas with high escape fractions, the gas still accounts for about half of the mass within the domain. As shown by the bottom right panel of Figure~\ref{fig:sims}, which shows the ionised gas fraction 0.5 Myr earlier, a large volume fraction of that gas is however already ionised, and is therefore more transparent to radiation. In the last sky maps shown in Figure~\ref{fig:skymaps}, two (partly) opaque regions remain. One large region has a high escape fraction (around 80\%) and two small regions are very opaque. The small high-opacity lines of sight may be plumes of dense gas ejected from the cluster, which can be seen in the gas projections shown in~\citet[][their Figure 1]{Cournoyer-Cloutier2024b}. The presence of partly or fully opaque regions at that time is consistent with the evolution of the cluster-forming region, which still contains $\sim100$ M$_{\odot}$ in gas by the end of the simulation. 

The evolution of the global escape fraction as a function of time is shown in Figure~\ref{fig:fEsc-time-M1}. We plot there both the escape fraction derived from individual sources with the geometric correction to account for source-centre offset (see Section~\ref{subsec:geo_correction}) and the escape fraction derived from assuming that all radiation comes from the centre of light. Throughout the rest of the paper, unless otherwise specified, we will use the escape fraction calculated from individual radiation sources. As inferred from the sky maps, the FUV escape fraction is consistently higher than the LyC escape fraction, due to the additional contribution of atomic hydrogen to the opacity for LyC photons. This difference between the two wavelength ranges is strongest in regions with low but non-zero FUV escape fractions, on the edges of opaque regions. Both wavelength ranges otherwise follow a similar evolution, with similar local minima and maxima.
The escape fraction generally increases with time, as dust is sputtered and gas is ionised by the radiation sources, and new radiation sources form. The evolution of the escape fraction is however not monotonic, and we note several small but sharp decreases. Those are discussed in Section~\ref{subsec:individual stars}. This non-monotonicity is milder when accounting for individual sources of radiation than when using the centre of light. At early times, this is the main difference between the two approaches. At late times, the escape fraction calculated from individual sources is higher and still increasing mildly by the end of the simulation. The escape fraction calculated from the centre of light, on the other hand, plateaus around $92\%$.

\subsection{Feedback from protostellar jets and massive stars}\label{subsec:jets}

\begin{figure*}
    \begin{minipage}{.495\textwidth}
    \includegraphics[width=\linewidth]{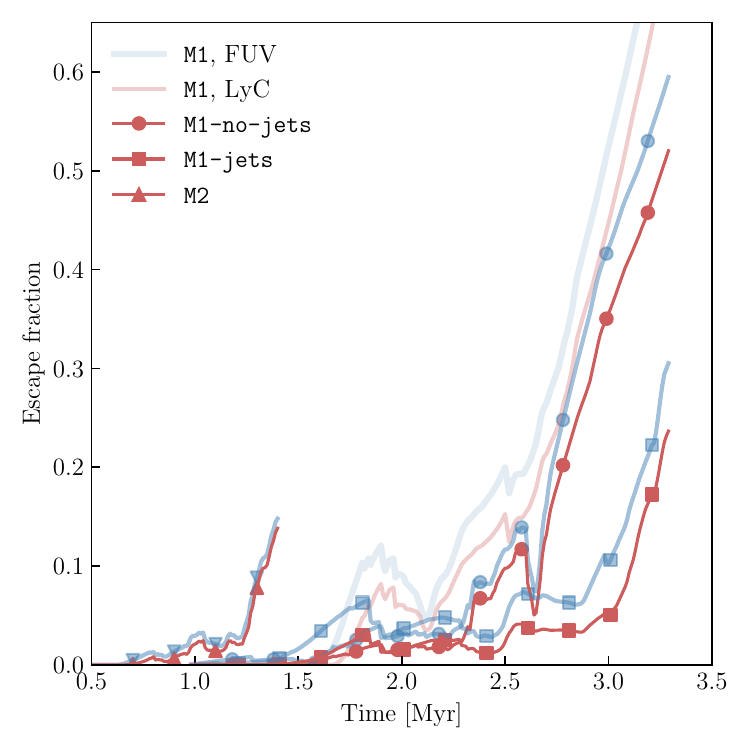}
    \end{minipage}
    \centering
    \begin{minipage}{.495\textwidth}
    \includegraphics[width=\linewidth]{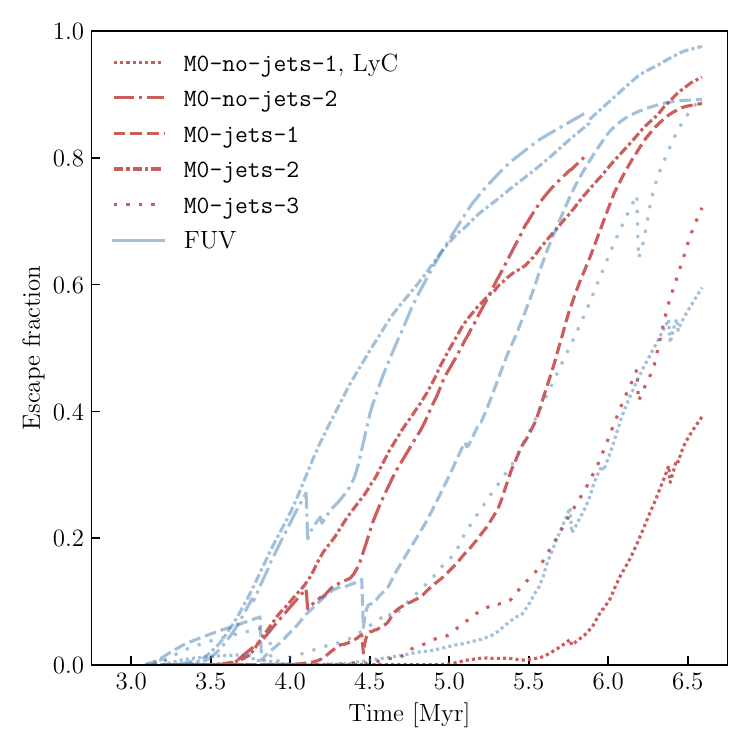}
    \end{minipage}
    \caption{Sky-averaged FUV (blue) and LyC (red) escape fractions as a function of time in all the simulations. The left panel compares \texttt{M1-jets}, \texttt{M1-no-jets}, and \texttt{M2} runs, with \texttt{M1} shown as a reference while the right panel compares the \texttt{M0} runs. For each simulation, the sky-averaged FUV escape fraction is larger than the LyC escape fraction; the difference between them increases with decreasing cloud mass.
    Note that the two panels use different scales for both axes to ensure readability. \texttt{M1} is truncated in the left panel but is shown in full in Figure~\ref{fig:fEsc-time-M1} in Section~\ref{subsec:m1-example}.}
    \label{fig:fEsc-time-M0}
\end{figure*}

Although all runs analysed in this paper display similar overall evolutionary trends as those described in Section~\ref{subsec:m1-example}, there are run-to-run variations that arise from the mass of the initial cloud and its embedded cluster, the presence or absence of protostellar jet feedback, and the formation time and mass of the most massive stars in this simulation. 
We show the time evolution of the sky-averaged escape fraction in all runs (with \texttt{M1} shown as a fainter reference line) in Figure~\ref{fig:fEsc-time-M0}. 
The overall shape of the escape fraction curves is very similar to the one shown in Figure~\ref{fig:fEsc-time-M1}, with dips in the escape fraction at early times and a clear increase of the escape fraction at late times. The dips always coincide in the FUV and LyC curves. All simulations except \texttt{M0-jets-2} show this non-monotonic behaviour. We also note that the difference between the FUV and LyC escape fractions increases with decreasing initial cloud mass. For example, the \texttt{M0} runs form fewer stars than \texttt{M1} (between 415 M$_{\odot}$ in \texttt{M0-jets-2} and 1615 M$_{\odot}$ in \texttt{M0-no-jets-1}). The overall ionising radiation field is therefore weaker, and there is more neutral gas within the simulation domain to interact with LyC radiation and lower its escape fraction.

\texttt{M2}, \texttt{M1-no-jets} and \texttt{M1-jets} do not reach a plateau in their escape fractions, and their escape fraction is still strongly increasing by the end of the simulations. We can nonetheless gain valuable insights by comparing them to each other and to \texttt{M1}. All runs shown in the left panel of Figure~\ref{fig:fEsc-time-M0} show clear and repeated non-monotonicity in their escape fractions. The evolution of \texttt{M1-no-jets} traces well the evolution of \texttt{M1}, to which is it very similar in terms of initial conditions and feedback mechanisms. The key difference between the runs is the threshold for wind and radiative feedback, which is fixed to 13~M$_{\odot}$ in \texttt{M1} but to 7~M$_{\odot}$ in \texttt{M1-no-jets}. \texttt{M1-jets} has a lower escape fraction than \texttt{M1-no-jets} but given that both escape fractions are increasing rapidly at the end of the simulation, it is not clear how long such a difference would persist.

The \texttt{M0} runs provide a more controlled sample. As most runs approach gas expulsion, it is possible to distinguish between differences in the overall evolution of the escape fraction and differences in timing. For example, although \texttt{M0-jets-2} had a LyC escape fraction more than three times larger than \texttt{M0-jets-1} 5 Myr after the start of the simulation, their escape fractions are within a few percents of each other by 6 Myr. The two simulations with the highest escape fractions in this suite are \texttt{M0-jets-2} and \texttt{M0-no-jets-2}, which both have an early-forming massive star. The presence of an early-forming massive star washes out the effects of jets on the global escape fraction. Both remaining runs with jets (\texttt{M0-jets-1}, \texttt{M0-jets-3}) then have the next highest escape fractions in that suite, followed by \texttt{M0-no-jets-1}. The difference between the two jets runs is comparable to the difference between \texttt{M0-jets-3} and \texttt{M0-no-jets-1}. These trends suggest that although jets contribute to increasing the escape fraction, they are not as important as the stochastic sampling of the high-mass end of the IMF. 

\begin{figure*}
\centering
\begin{minipage}[t]{.33\textwidth}
  \centering
  \includegraphics[width=\linewidth, clip=True, trim=0cm 0cm 0cm 0cm]{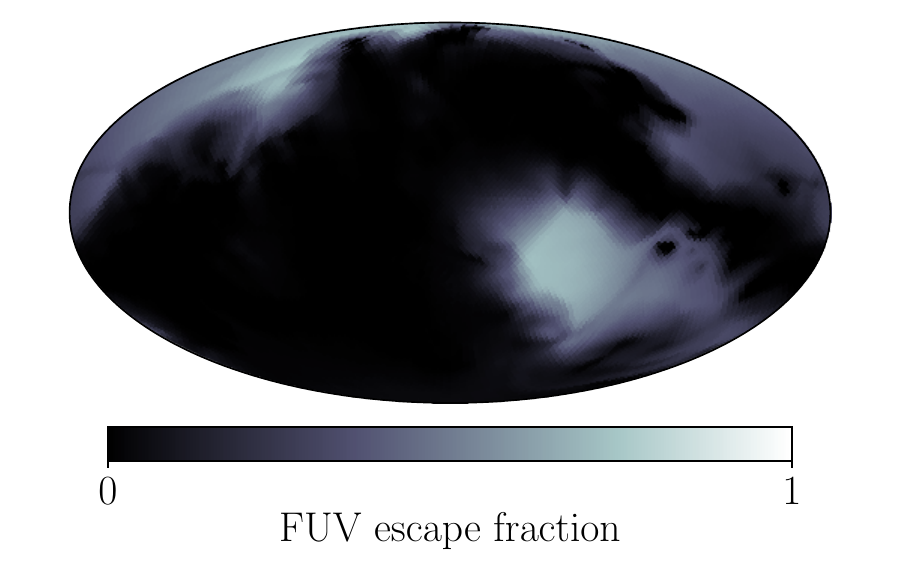}
\end{minipage}%
\begin{minipage}[t]{.33\textwidth}
  \centering
  \includegraphics[width=\linewidth, clip=True, trim=0cm 0cm 0cm 0cm]{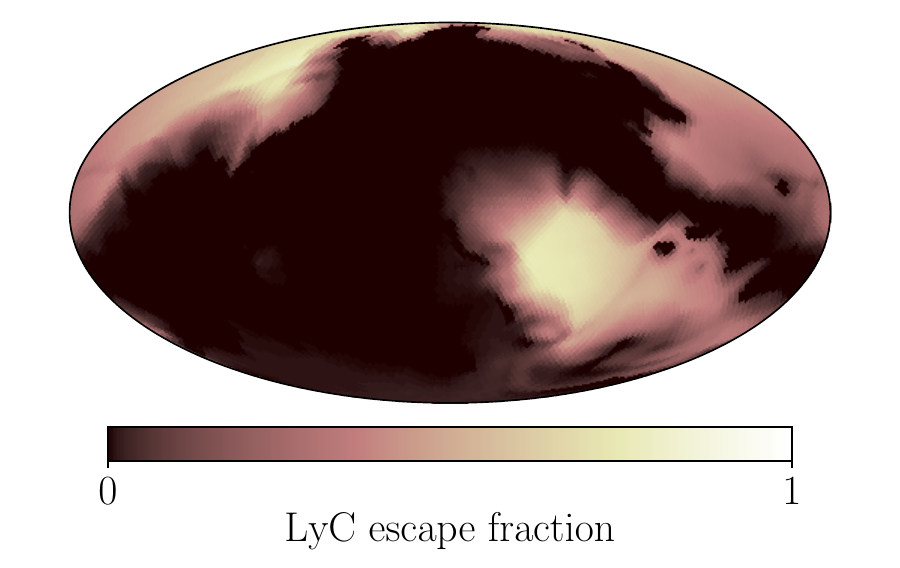}
\end{minipage}%
\begin{minipage}[t]{.33\textwidth}
  \centering
  \includegraphics[width=\linewidth, clip=True, trim=0cm 0cm 0cm 0cm]{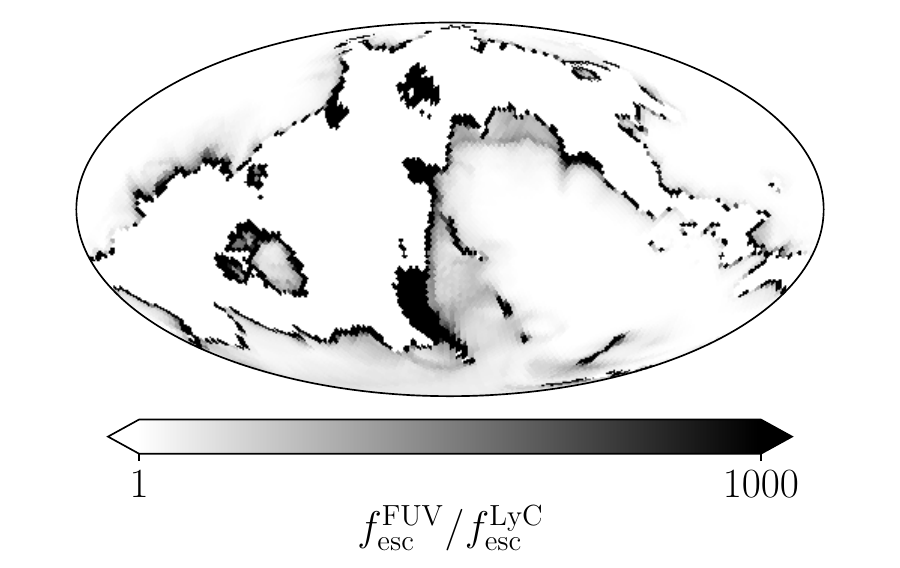}
\end{minipage}
\caption{Mollweide projections of the FUV and LyC escape fractions calculated 7 pc from the domain centre, as well as their ratio, for the last snapshot of \texttt{M2}. As shown in Figure~\ref{fig:skymaps}, the ratio of FUV to LyC escape is largest at the edges between the opaque regions and transparent regions.}
\label{fig:skymaps_M2}
\end{figure*}

\begin{figure*}
\centering
\begin{minipage}[t]{.33\textwidth}
  \centering
  \includegraphics[width=\linewidth, clip=True, trim=0cm 2.5cm 0cm 0cm]{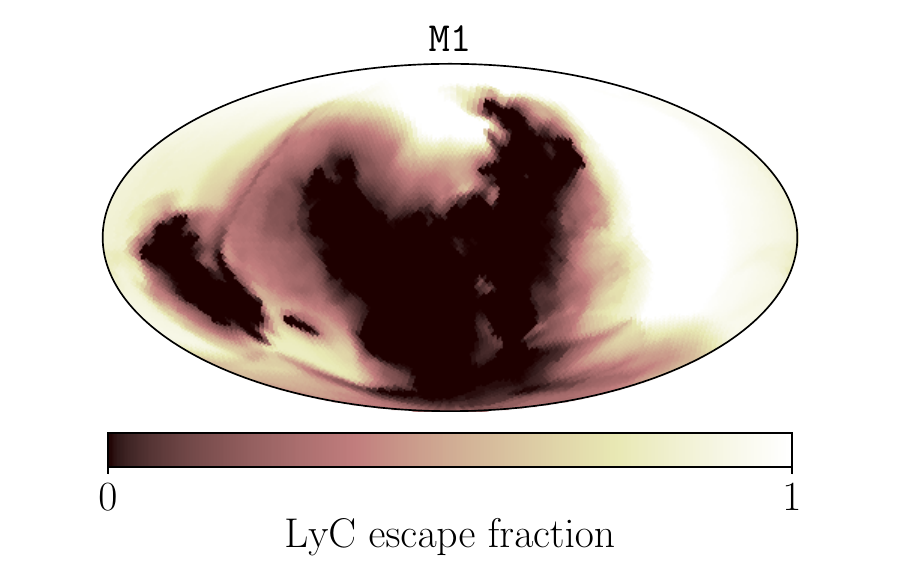}
\end{minipage}%
\begin{minipage}[t]{.33\textwidth}
  \centering
  \includegraphics[width=\linewidth, clip=True, trim=0cm 2.5cm 0cm 0cm]{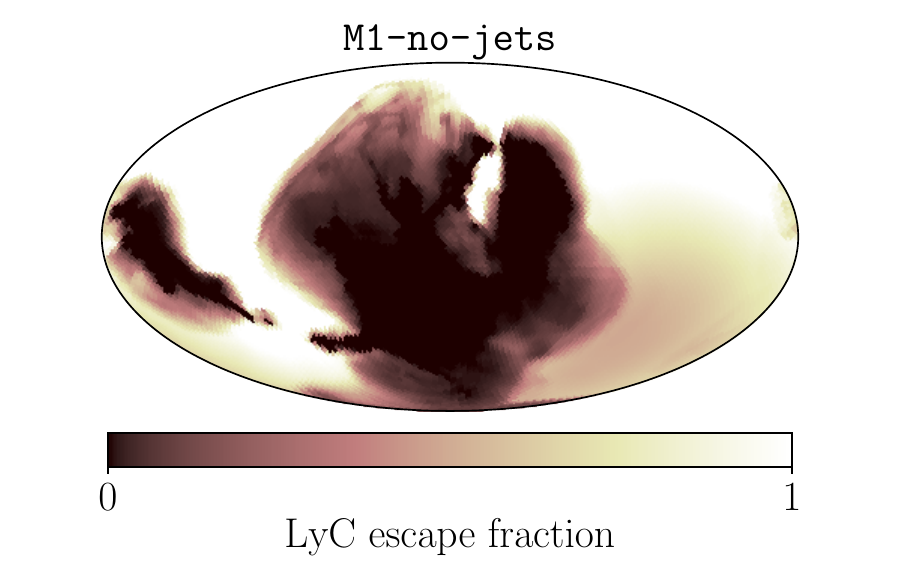}
\end{minipage}%
\begin{minipage}[t]{.33\textwidth}
  \centering
  \includegraphics[width=\linewidth, clip=True, trim=0cm 2.5cm 0cm 0cm]{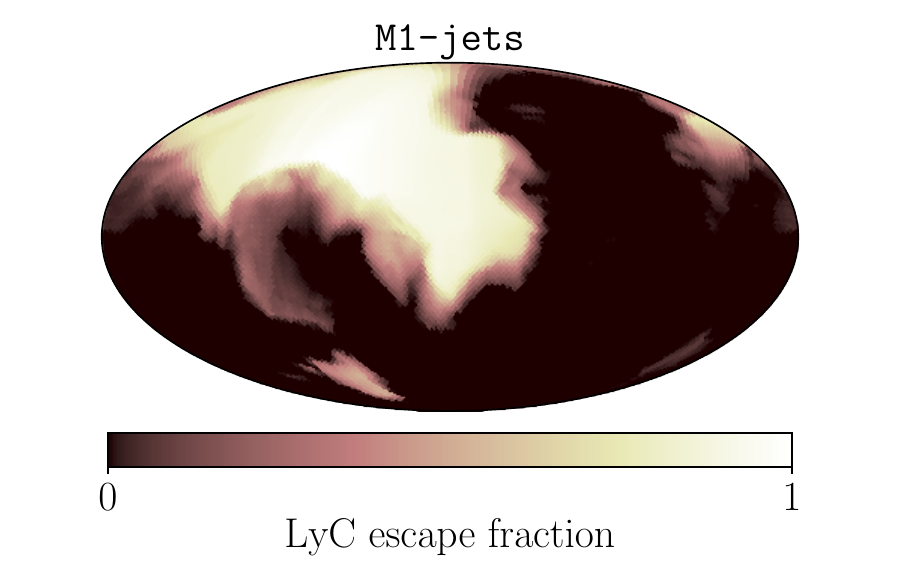}
\end{minipage}
\vspace{0.1cm}
\includegraphics[width=0.33\linewidth, clip=True, trim=0cm 0cm 0cm 7.3cm]{Figures/sky_misc/M1_no_jets_LyC_sky.pdf}
\caption{Mollweide projections of the LyC escape fraction calculated 7 pc from the domain centre for the last snapshot of \texttt{M1-no-jets} (centre) and \texttt{M1-jets} (right) and the corresponding snapshot of \texttt{M1} (left). Despite the difference in the feedback mass threshold between \texttt{M1} and \texttt{M1-no-jets}, the general features of sky map are similar, with opaque and transparent regions located in the same parts of the sky. \texttt{M1-jets}, on the other hand, exhibits very different features.}
\label{fig:skymaps_M1}
\end{figure*}

We confirm in Figure~\ref{fig:skymaps_M2} that the comparison between the FUV and LyC sky maps investigated in Figure~\ref{fig:skymaps} also hold for \texttt{M2}. We show both sky maps at the last snapshot of the simulation. We find a large, irregular region that is fully opaque to radiation, as well as large connected region that remains partly obscured by dust and, around the boundaries, by neutral gas. We also compare in Figure~\ref{fig:skymaps_M1} the LyC escape fraction sky maps for \texttt{M1}, \texttt{M1-no-jets} and \texttt{M1-jets}, at the last snapshot of \texttt{M1-jets}. Although \texttt{M1-no-jets} has a lower sky-averaged escape fraction than \texttt{M1}, the location and size of the opaque regions is visually similar in both simulations. Some of the transparent regions in \texttt{M1-jets}, in particular in the left half of the sky map, are also more transparent than \texttt{M1}, which suggests that the lower-mass feedback stars do play a role in heating or removing low-density gas. The radiation escape in \texttt{M1-jets}, on the other hand, occurs in a different part of the cloud.

\begin{figure*}
\centering
\begin{minipage}[t]{.33\textwidth}
  \centering
  \includegraphics[width=\linewidth, clip=True, trim=0cm 2.5cm 0cm 0cm]{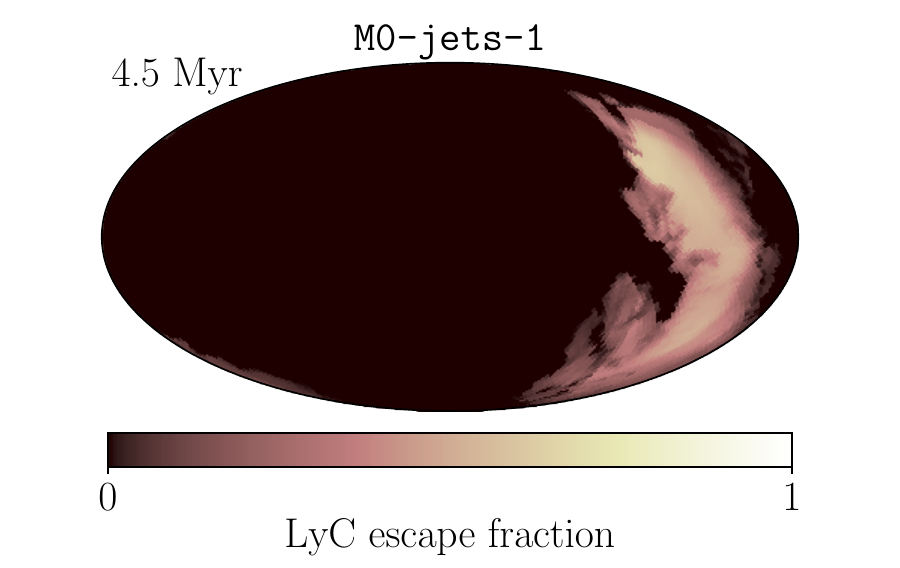}
  \includegraphics[width=\linewidth, clip=True, trim=0cm 2.5cm 0cm 0cm]{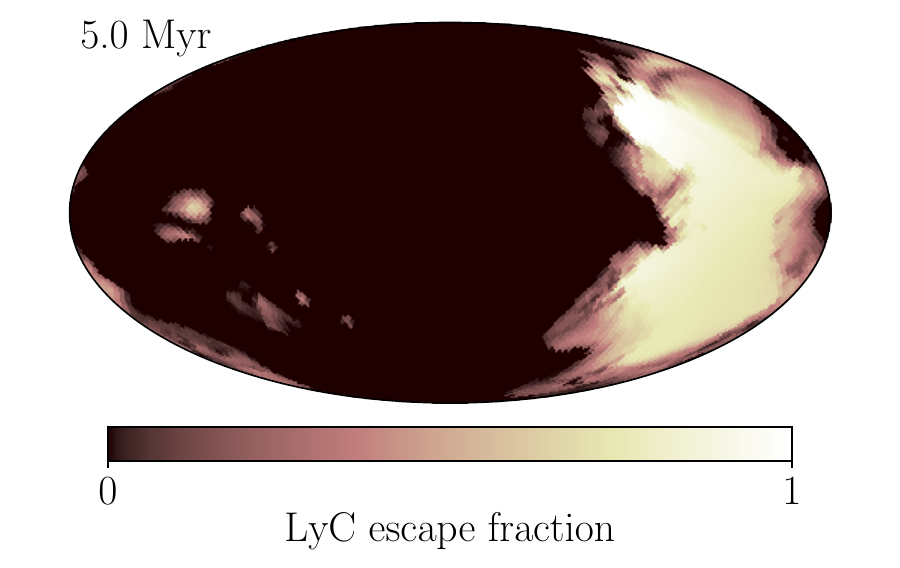}
  \includegraphics[width=\linewidth, clip=True, trim=0cm 2.5cm 0cm 0cm]{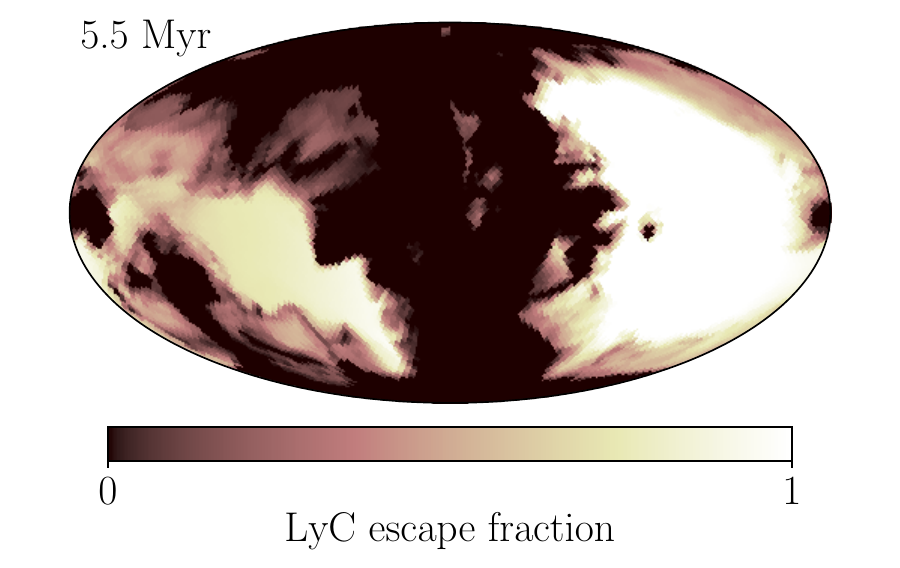}
  \includegraphics[width=\linewidth, clip=True, trim=0cm 2.5cm 0cm 0cm]{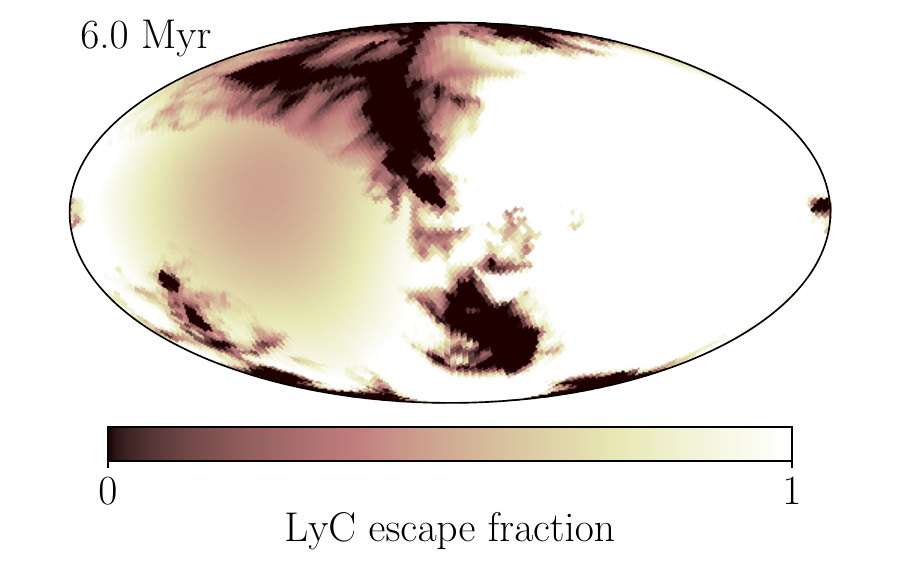}
  \includegraphics[width=\linewidth, clip=True, trim=0cm 2.5cm 0cm 0cm]
  {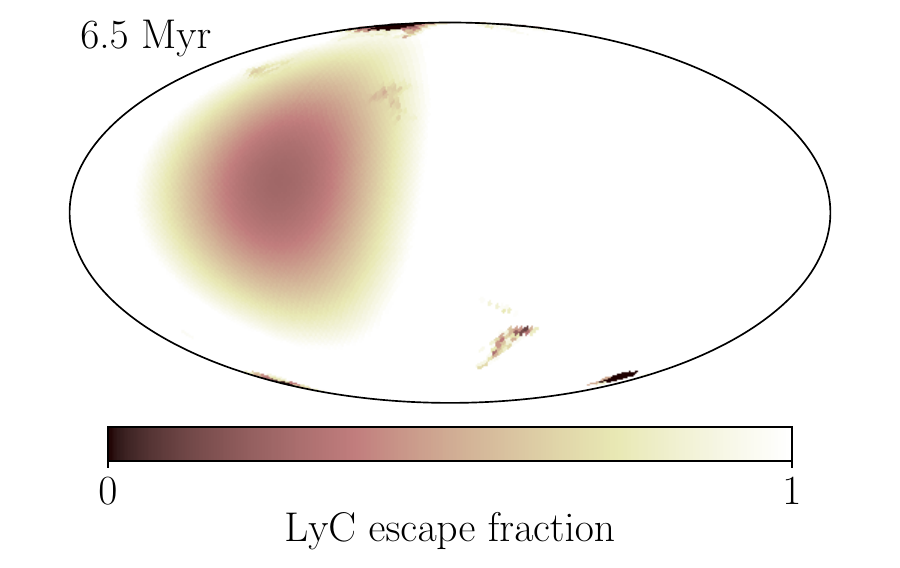}
\end{minipage}%
\begin{minipage}[t]{.33\textwidth}
  \centering
  \includegraphics[width=\linewidth, clip=True, trim=0cm 2.5cm 0cm 0cm]{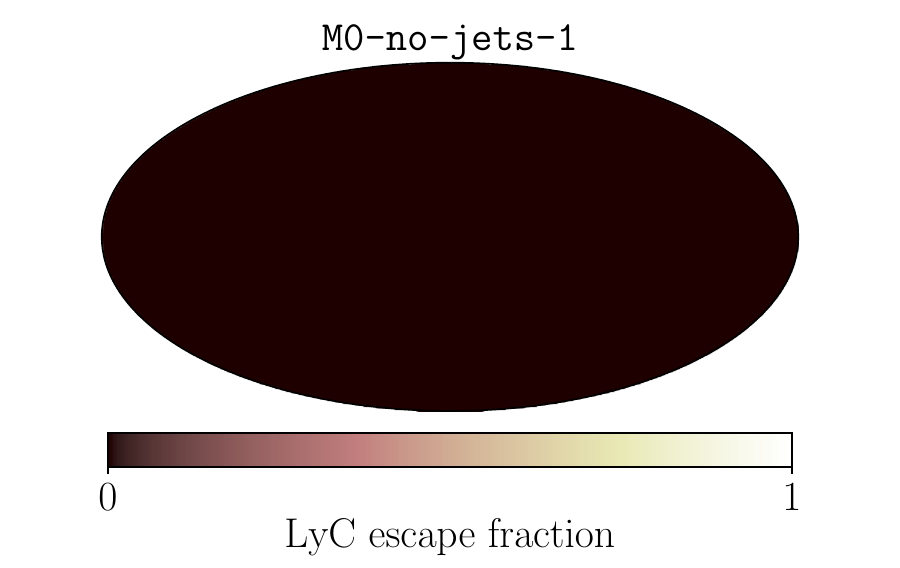}
  \includegraphics[width=\linewidth, clip=True, trim=0cm 2.5cm 0cm 0cm]{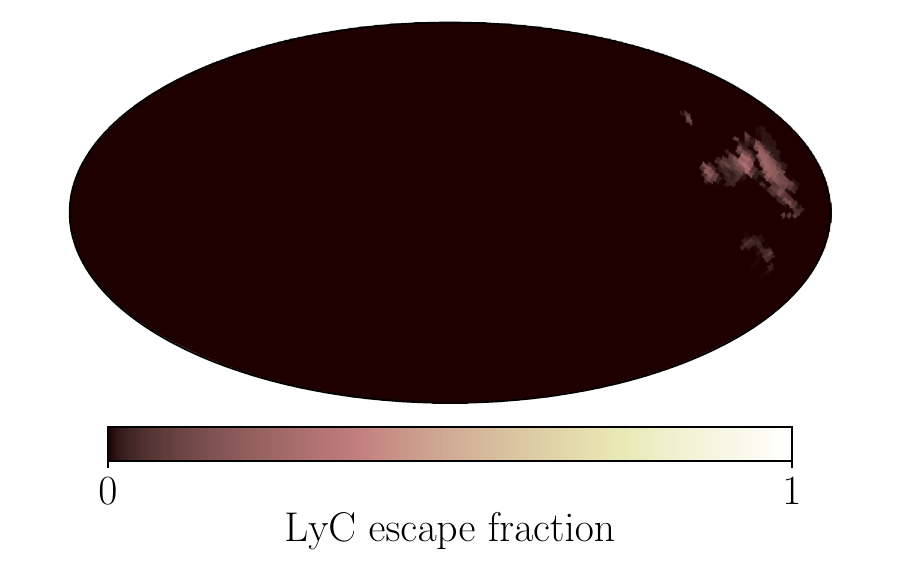}
  \includegraphics[width=\linewidth, clip=True, trim=0cm 2.5cm 0cm 0cm]{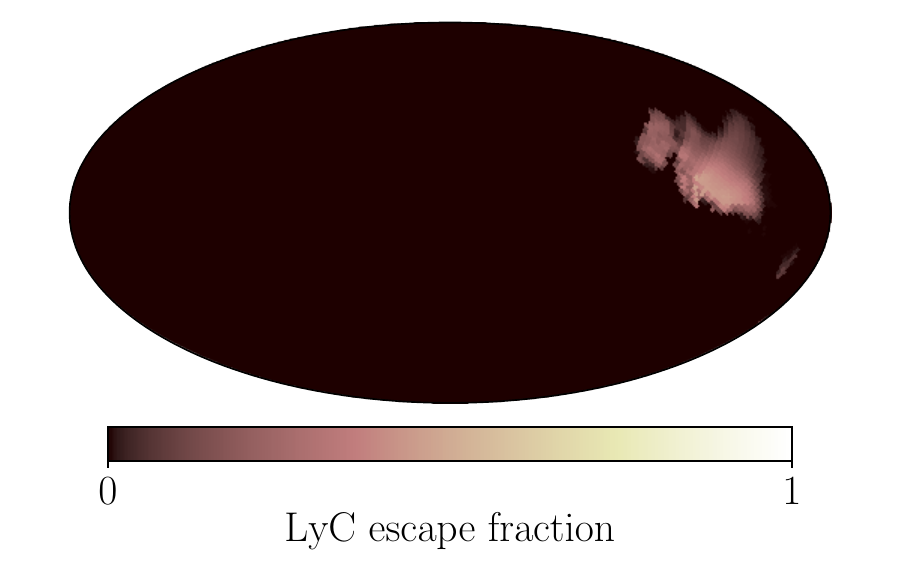}
  \includegraphics[width=\linewidth, clip=True, trim=0cm 2.5cm 0cm 0cm]{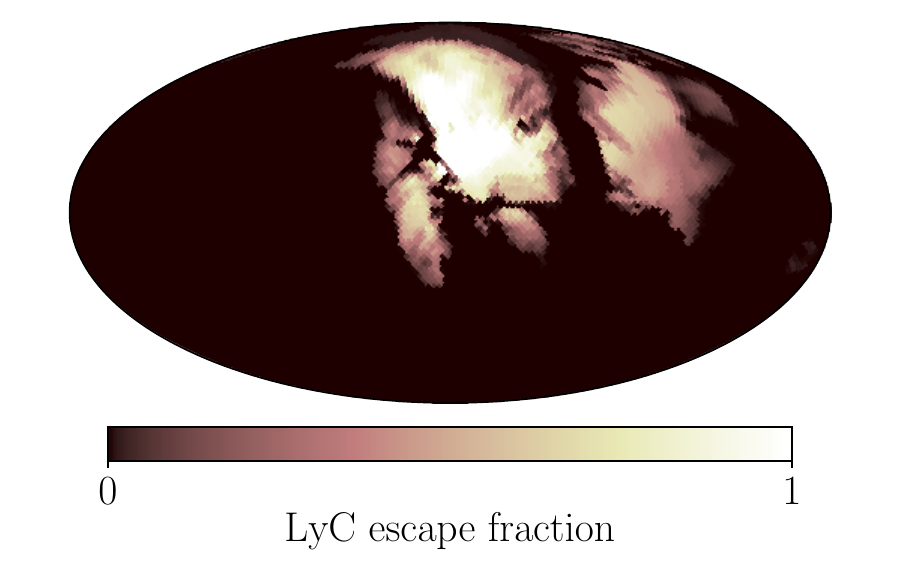}
   \includegraphics[width=\linewidth, clip=True, trim=0cm 0cm 0cm 0cm]{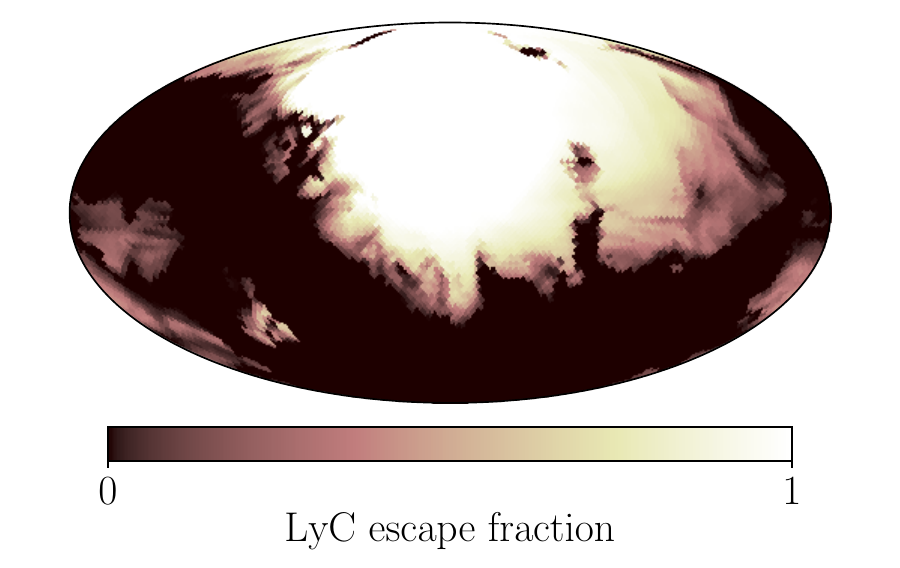}
\end{minipage}%
\begin{minipage}[t]{.33\textwidth}
  \centering
  \includegraphics[width=\linewidth, clip=True, trim=0cm 2.5cm 0cm 0cm]{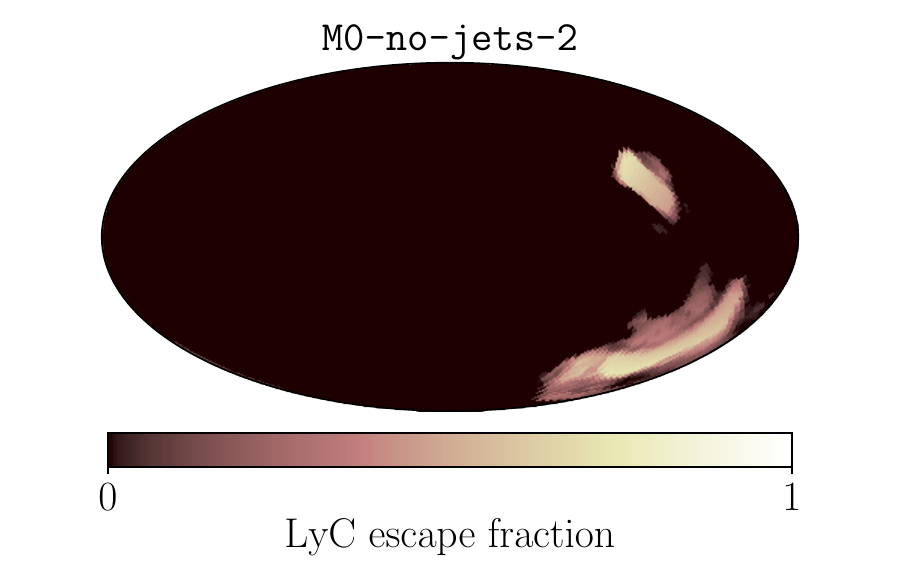}
  \includegraphics[width=\linewidth, clip=True, trim=0cm 2.5cm 0cm 0cm]{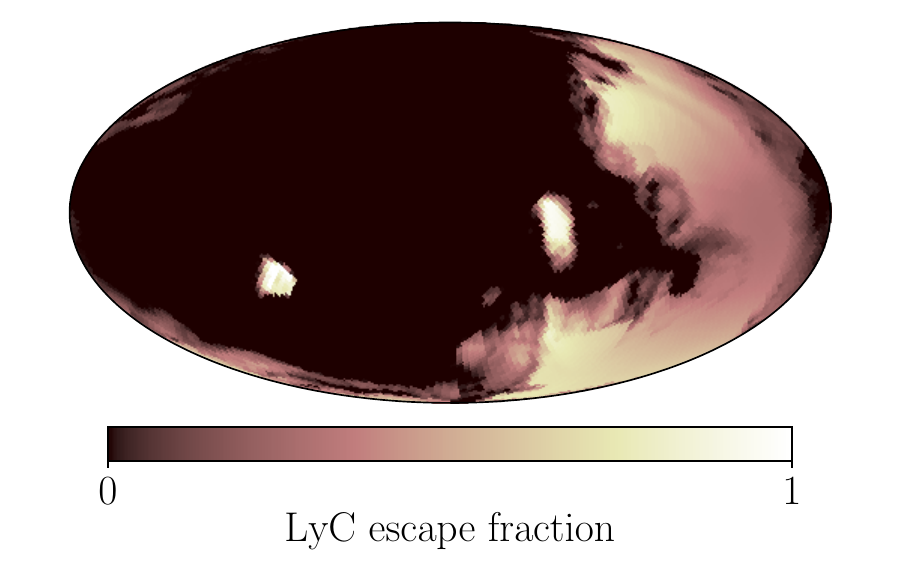}
  \includegraphics[width=\linewidth, clip=True, trim=0cm 2.5cm 0cm 0cm]{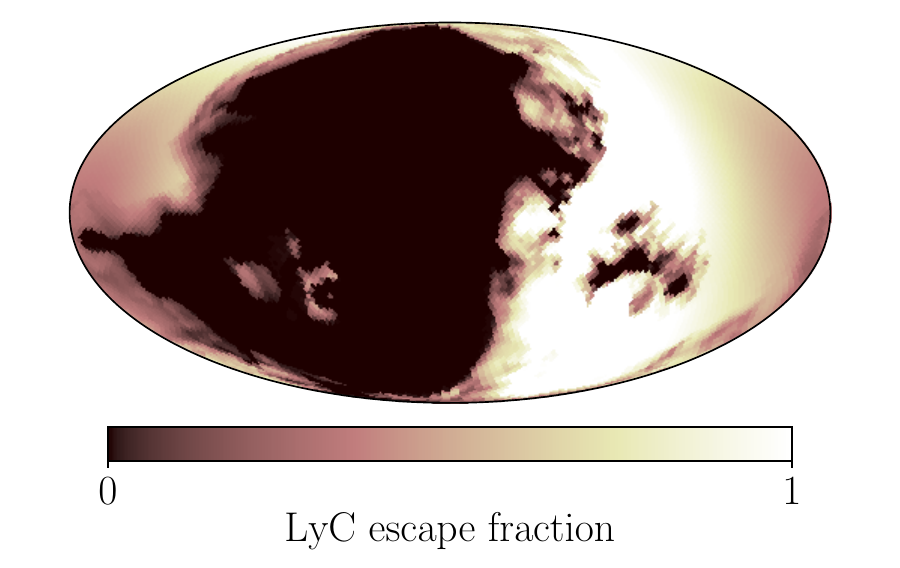}
    \includegraphics[width=\linewidth, clip=True, trim=0cm 2.5cm 0cm 0cm]{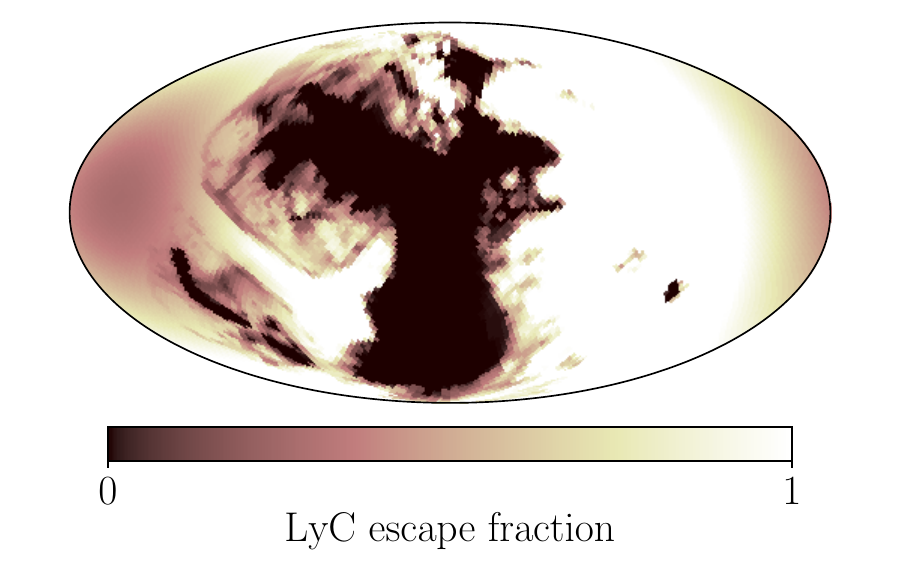}
\end{minipage}
\caption{Mollweide projections of the LyC escape fraction for a subset of the 5 x 10$^3$ M$_{\odot}$ clouds, calculated 7 pc from the centre of the cloud at 0.5 Myr intervals. From left to right, the runs are \texttt{M0-jets-1}, \texttt{M0-no-jets-1}, and \texttt{M0-no-jets-2}, the last of which formed a $\sim60$ M$_{\odot}$ star early in the simulation. Note that \texttt{M0-no-jets-2} was stopped earlier than the other simulations due to numerical instabilities late in the run. The runs with stronger feedback (from a massive star or from jets) clear out escape channels earlier than \texttt{M0-no-jets-1}, and have higher escape fractions.}
\label{fig:skymaps_M0}
\end{figure*}

We present maps of the LyC escape fractions for \texttt{M0-jets-1}, \texttt{M0-no-jets-1}, and \texttt{M0-no-jets-2} in Figure~\ref{fig:skymaps_M0}. 
Inspecting the Mollweide projections in Figure~\ref{fig:skymaps_M0}, we find that the simulations with different modes of feedback evolve differently, as expected from their global escape fractions. The first simulation, among those shown in Figure~\ref{fig:skymaps_M0}, that develops channels with non-zero escape fraction is the one with jets, \texttt{M0-jets-1}. It is then followed by \texttt{M0-no-jets-2}, which does not have jets but forms a 60 M$_{\odot}$ star early. These two runs with significant feedback (\texttt{M0-jets-1} and \texttt{M0-no-jets-2}) follow broadly similar evolutions in terms of the overall escape fraction, while the evolution of M0-no-jet-1, which does not have either jet feedback or an early forming massive star, is comparatively delayed. Visual inspection of Figure~\ref{fig:skymaps_M0} suggests that the escape channels are patchier in the run with jets, with more complex and less smooth boundaries between the opaque and transparent regions. Those differences can be investigated by looking at measures of anisotropy in the escape fraction distribution, which we will describe in Sections~\ref{subsec:los}--\ref{subsec:genus}.

\subsection{Pixel-scale spatial variations}\label{subsec:los}

In this section and the next, we investigate spatial variation in the escape fractions by comparing those escape fractions between lines of sight. We first consider pixel-to-pixel variations and follow the spread in escape fractions through through any single face as a function of time. We focus on the sky map from the third row of Figure~\ref{fig:skymaps} to demonstrate the pixel-to-pixel spatial variations, because this sky map is visibly anisotropic, and also includes large regions with both low and high escape fractions. We can build an intuition for the distribution of escape fractions for different lines of sight by comparing the distribution of escape fractions along each line of sight to the sky map. 

\begin{figure}
    \centering
    \includegraphics[width=\linewidth]{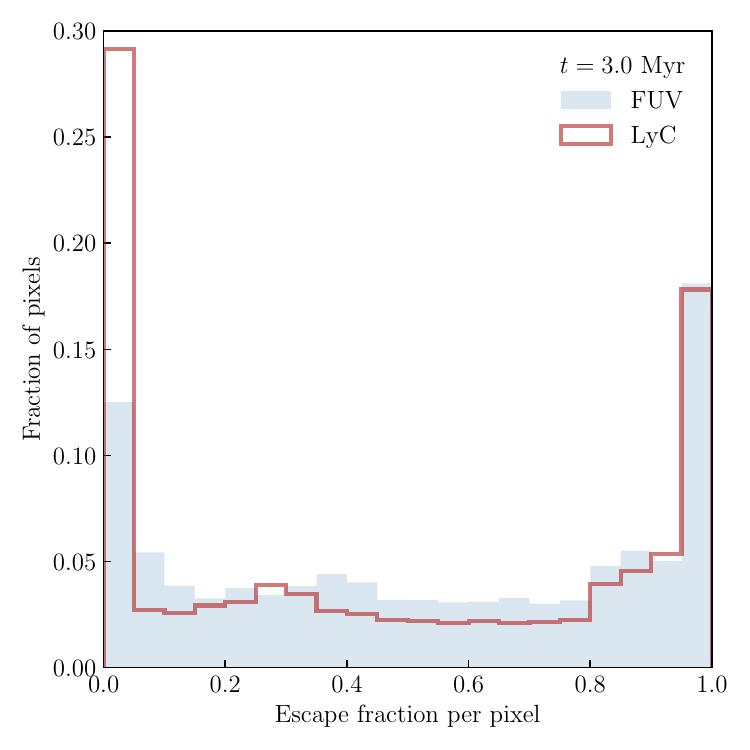}
    \includegraphics[width=\linewidth]{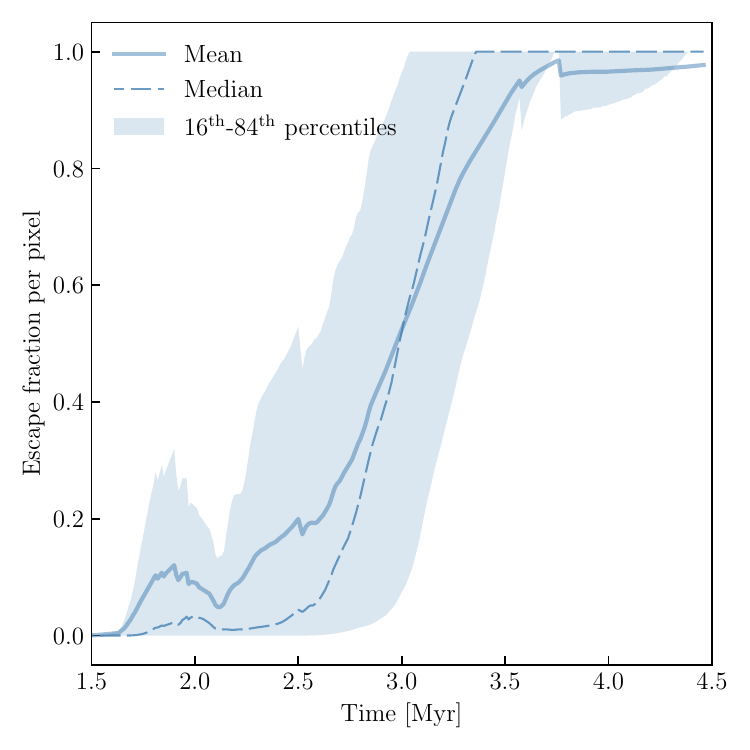}
    \caption{\textit{Top:} Distribution of escape fractions through each pixel for LyC (red line) and FUV (blue shaded region) radiation, for \texttt{M1} at $t=3.0$~Myr. The largest difference between the distributions is in the lowest escape fraction bin, due to the contributions from atomic hydrogen to LyC opacity. \textit{Bottom:} Time evolution of the distribution of FUV escape fractions through each pixel in \texttt{M1}. The solid line denotes the mean, the dashed line denotes the median, and the shaded region indicates the 16$^{\mathrm{th}}$ to 84$^{\mathrm{th}}$ percentiles.}
    \label{fig:ind-LOS}
\end{figure}

We present in Figure~\ref{fig:ind-LOS} the distribution of FUV and LyC escape fractions per \textsc{HEALPix} pixel for the third row of Figure~\ref{fig:skymaps}. The main difference between the two distributions is in the lowest escape fraction bin, between 0 and 5\%, in which there are twice as many pixels for LyC radiation than for FUV radiation. As discussed previously, this is expected because the LyC radiation also interacts with atomic hydrogen. The differences between the distributions are much smaller at the high escape fraction end. The distribution is very non-Gaussian, with two strong modes at escape fractions of 0-5\% and 95-100\%. The 16$^{\mathrm{th}}$-84$^{\mathrm{th}}$ percentile interval, for this snapshot, would cover a range of escape fraction from the 5-10\% bin to the 95-100\% bin.

We can further investigate how the mean (which is also the global escape fraction), median, and 16$^{\mathrm{th}}$-84$^{\mathrm{th}}$ percentile interval of the distribution evolves as a function of time. We do so in the bottom panel of Figure~\ref{fig:ind-LOS} for \texttt{M1}. As done for Figure~\ref{fig:tau_dust_corr}, we consider here the FUV band only, which traces the dust optical depth directly. The breadth of the distribution is greatest around 3 Myr, and therefore around the snapshot investigated in the upper panel of Figure~\ref{fig:ind-LOS}. The increase in the median value is steeper than the increase in the mean value, remaining close to 0\% until the global escape fraction reaches 20\% and reaching 100\% while the global escape fraction remains around 80\%. This is due to the bimodality of the distribution illustrated in the top panel of Figure~\ref{fig:ind-LOS}. The evolution of the distribution confirms our conclusion from the sky maps that the escape fraction grows first through specific channels, and that obscured regions remain even when most of the region has become transparent to radiation. We note that the dip and peak features present in the global escape fraction are also traced by in the high percentile values (for the early peaks) and the low percentile values (for the late dip). 

\subsection{Anisotropy measured over different solid angles}\label{subsec:anisotropy}

\begin{figure}
    \centering
    \includegraphics[width=\linewidth]{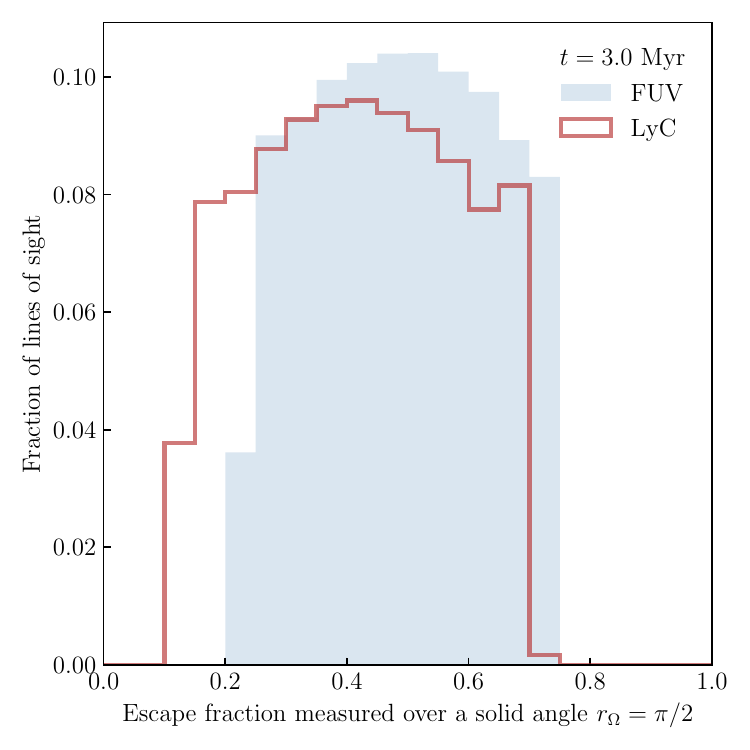} 
    \includegraphics[width=\linewidth, clip=True, trim=0cm 0cm 0cm 0cm]{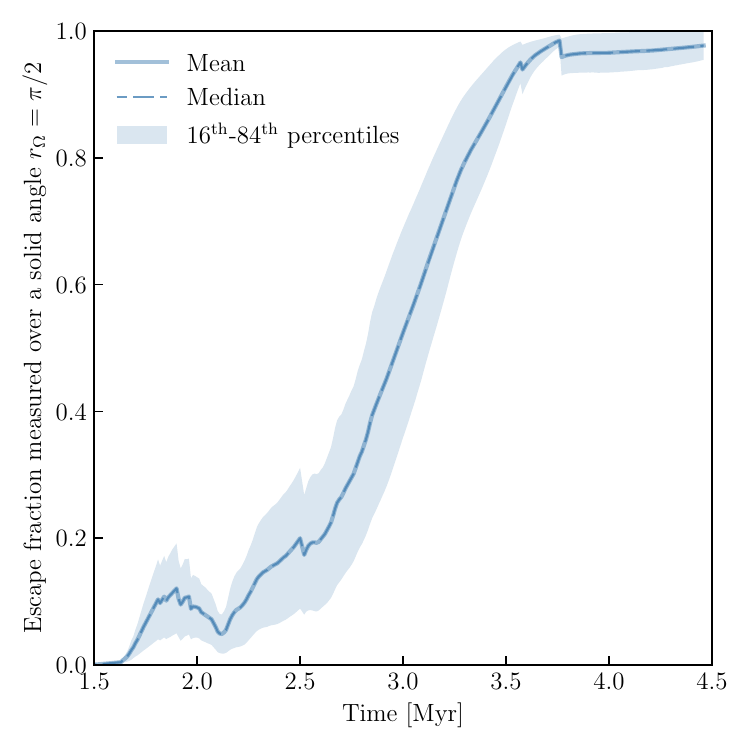}
    \caption{\textit{Top:} Distribution of observed escape fractions along each half-sphere for \texttt{M1} at $t=3.0$ Myr. The red line corresponds to LyC radiation, and the blue shaded region corresponds to FUV radiation. \textit{Bottom:} Time evolution of the distribution of FUV escape fractions through each half-sphere for \texttt{M1}. The solid line denotes the mean, the dashed line (overlaid with the mean) denotes the median, and the shaded region indicates the 16$^{\mathrm{th}}$ to 84$^{\mathrm{th}}$ percentiles.}
    \label{fig:LOS-obs}
\end{figure}

\begin{figure*}
    \centering
    \includegraphics[width=\linewidth]{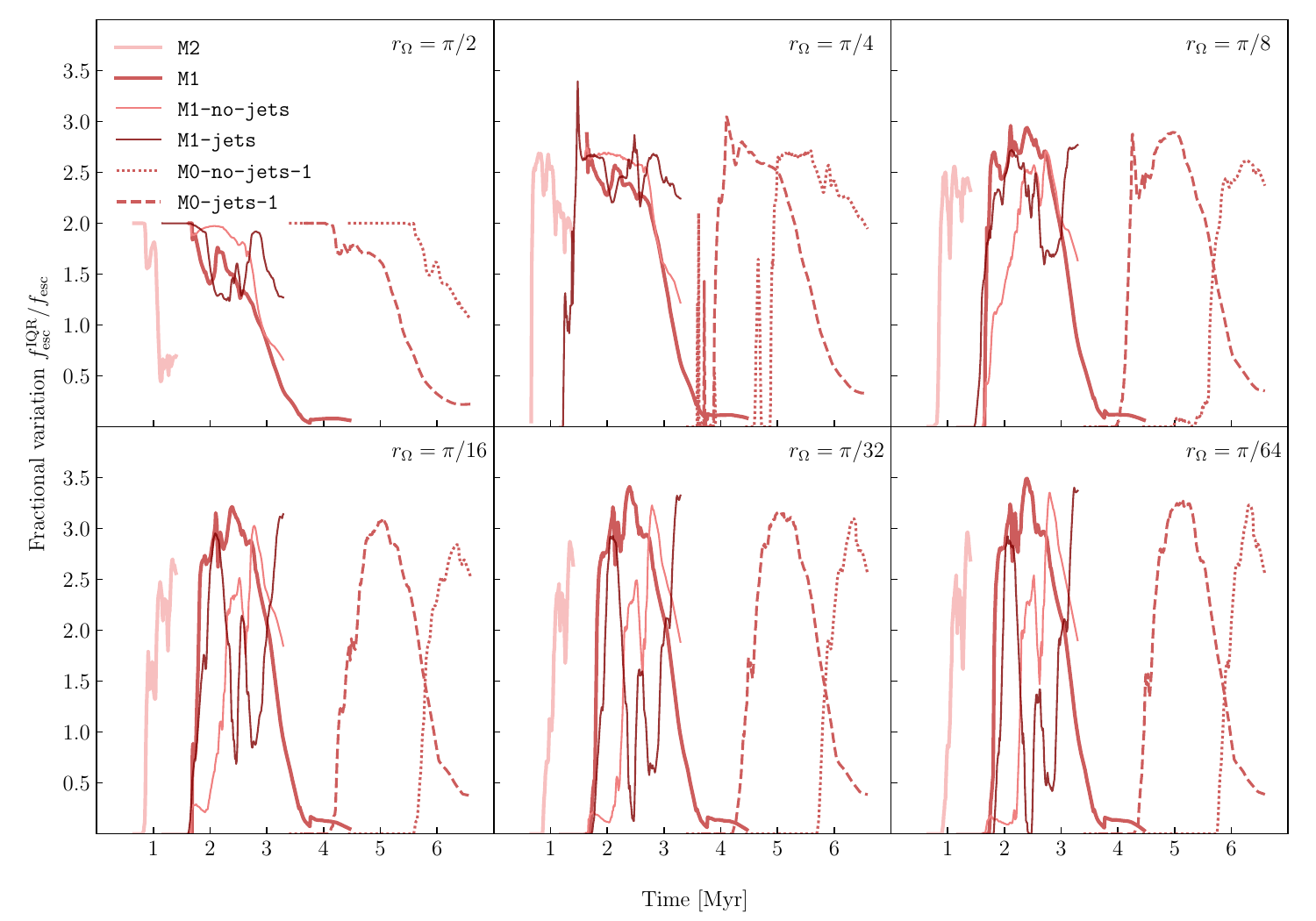}
    \caption{Fractional variation in the LyC escape fraction per solid angle as function of as a function of time. Each line style corresponds to a simulation listed in the plot. There is a large degree of anisotropy that persists at all scales considered until the escape fraction approaches unity (see Figure~\ref{fig:fEsc-time-M0}).}
    \label{fig:anisotropy-IQR}
\end{figure*}

We extend the analysis presented in Section~\ref{subsec:los} to a range of solid angles: we consider the region of the sphere within a radius $r_{\Omega}$ of each pixel centre~(following Almada Monter et al. in prep.). We then evaluate the ratio between the interquartile range of escape fractions $f_{\mathrm{esc}}^{\mathrm{IQR}}$ and the spatially-averaged escape fractions $f_{\mathrm{esc}}$. High ratios correspond to a high degree of anisotropy. We calculate this ratio for each factor of 2 in radius between $r_{\Omega} = \pi/2$ and $r_{\Omega} = \pi/64$, where smaller values of $r_\Omega$ correspond to smaller scale anisotropy and vice versa. To build an intuition of how the underlying distribution of escape fraction per sold angle evolves, we first show an example for the half-sphere, $r_{\Omega} = \pi/2$, in Figure~\ref{fig:LOS-obs}. We then show the evolution of the fractional variation as a function of global escape fraction in Figure~\ref{fig:anisotropy-IQR}. For this section, as well as Sections~\ref{subsec:power_spectrum} and~\ref{subsec:genus}, we use only the LyC escape fractions, as those relate more directly to observations. 

The minimum variation between lines of sight can be found by comparing what is the escape fraction along each half-sphere, which corresponds to the maximum surface area that could be visible to an observer. The distribution for \texttt{M1} at $t=3.0$ Myr is shown in the top panel of Figure~\ref{fig:LOS-obs} while its time evolution is shown in the bottom panel. This escape fraction is calculated by taking the average escape fraction for each possible half-sphere, centered on each pixel. The shift in the maximum between the LyC and FUV bands, confirming that some regions are more opaque to LyC than to FUV can also be observed in this plot. An important implication of the distribution of escape fractions shown in Figure~\ref{fig:LOS-obs} is that the distribution of escape fractions remains broad even when averaged over a half-sphere, suggesting that spatial variations are present at even the largest scales. We do note, however, that the distribution of escape fractions calculated for $r_\Omega$ is unimodal, resulting in intermediate escape fractions (40-60\%) measured over a half-sphere. Figure~\ref{fig:anisotropy-IQR} shows that for a global FUV escape fraction around 50\%, as shown in the upper panel, different viewing angles can yield observed escape fractions as low as 20-25\% and as high as 70-75\%, respectively 50\% smaller and greater than the sky-averaged value. 

We also plot this escape fraction averaged over $r_\Omega = \pi/2$ for \texttt{M1} as a function of time in the bottom panel of Figure~\ref{fig:LOS-obs}.  We plot the mean value, the median value, and region between the 16$^{\mathrm{th}}$ and 84$^{\mathrm{th}}$ percentiles, and once more show the distribution of FUV escape fractions only to trace the dust directly. The mean and median escape fractions are very close and follow each other for the entire evolution, in contrast with the distribution for individual pixels. The spread in escape fractions observed over half-spheres persists until the end of the simulation. This is consistent with our expectations from the sky maps, as most remaining dust sits in one specific region of the simulation once star formation has stopped and feedback has removed most of the gas and dust. We note that the distribution of escape fractions per pixel is broader than that of escape fractions per half-sphere because of the bimodality of the pixel distribution, as shown in Figure~\ref{fig:ind-LOS}. 

For the full range of solid angles, we now consider \texttt{M1} and the \texttt{M0} suite, to include all simulations reaching gas expulsion and, for the \texttt{M0} suite, the other simulations run with the same parameters. Because we now derive only one value per solid angle for each snapshot, we now consider the LyC band to capture the full breadth of the distribution of escape fractions. We calculate an escape fraction over each solid angle $r_\Omega$ centered on each pixel, and then compare its interquartile range to the escape fraction that this solid angle would have if the escaping radiation was isotropic. Values above 1 indicate that the spread between the central 50\% of the values is larger than the sky-averaged escape fraction, and therefore that there is a large degree of spatial anisotropy on that scale. 

There is no systematic difference in the evolution of $f_{\mathrm{esc}}^{\mathrm{IQR}}/f_{\mathrm{esc}}$ for runs with or without jets. All runs follow the same general evolution. The larger-scale anisotropy ($r_{\Omega}=\pi/2, \pi/4$) reaches its highest value at early times, which correspond to low escape fractions ($\lesssim5\%$). At these early times, all the radiation escapes from one channel or clustered channels. The smaller-scale anisotropy peaks at slightly later times, after the escape fractions have increased to $\sim10-20\%$. It then persists until the runs reach high escape fractions. Comparing Figures~\ref{fig:fEsc-time-M0} and~\ref{fig:anisotropy-IQR} shows that the fractional variation only drops below unity (indicating that the spread of escape fractions within the interquartile range only becomes smaller than the escape fraction itself) for escape fractions $\gtrsim70\%$. The evolution of the fractional variation of escape fractions over spatial scales $r_{\Omega}=\pi/32$ and $r_{\Omega}=\pi/64$ is very similar, suggesting little additional anisotropy on scales smaller than $r_{\Omega}=\pi/32$. The anisotropy over scales  $r_{\Omega}=\pi/8$ and $r_{\Omega}=\pi/32$ also evolves similarly at moderate to high escape fractions, although their maximum values are smaller than for $r_{\Omega}=\pi/32$. 

Comparing the simulations with different cloud masses, there are hints that the evolution of anisotropy is increasingly complex with increasing cloud mass. In particular, the low fractional variation for $r_\Omega=\pi/2$ and high fractional variation for small $r_\Omega$ of \texttt{M2}, in addition to the sky maps shown in Figure~\ref{fig:skymaps_M2} with few regions with escape fractions above 50\%, suggests that the escape of radiation occurs via narrow channels. \texttt{M1-jets} also shows different evolutionary trends from the other simulations, showing two local maxima in the anisotropy as a function of time, for each spatial scale. The other simulations only have one clear maximum which, when interpreted with the sky maps, suggests that their evolution is driven by the growth of one main escape channel.

\subsection{Power spectrum}\label{subsec:power_spectrum}

\begin{figure}
    \centering
    \includegraphics[width=\linewidth]{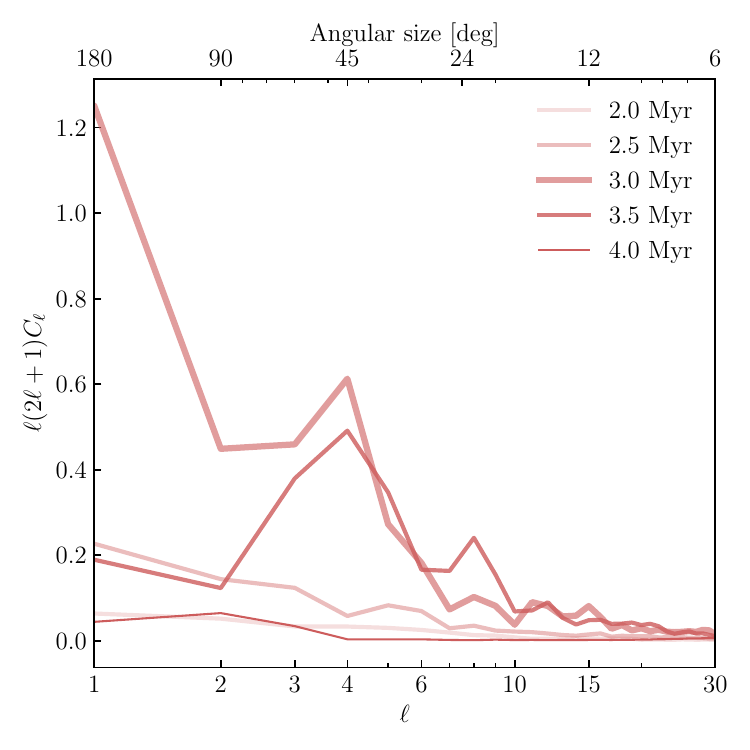}
    \includegraphics[width=\linewidth]{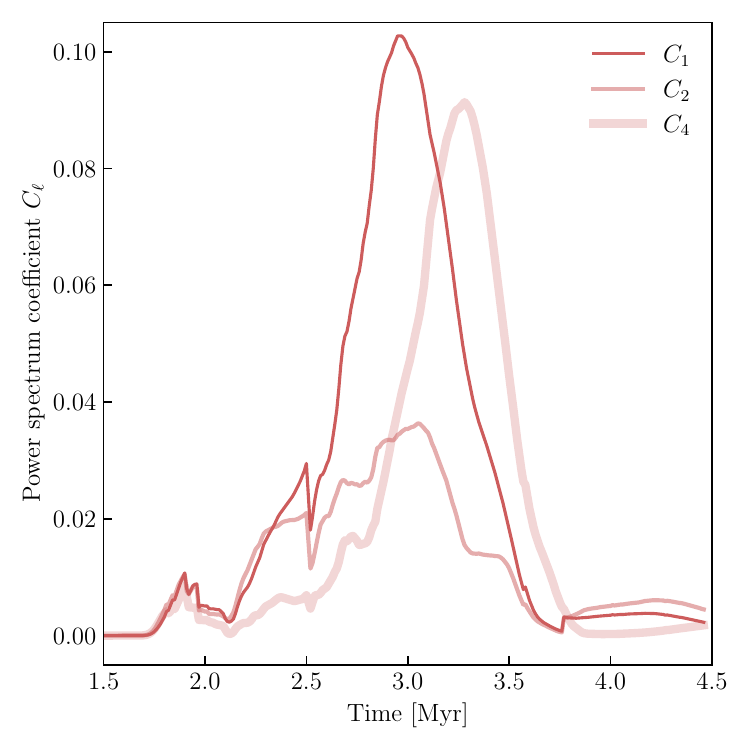}
\caption{\textit{Top:} Power contained at each spatial scale for the five times shown in Figure~\ref{fig:skymaps}, as a function of $\ell$ and of the angular scale. \textit{Bottom:} Coefficients $C_{\ell}$ of the spherical harmonics for $\ell=1, 2, 4$ as a function of time. Both panels use power spectra derived from LyC radiation in \texttt{M1}.}
\label{fig:power-spectra}
\end{figure}

To describe the structure of the escape channels, one of the measures we use is a power spectrum as calculated by spherical harmonics. We use \textsc{healpy} directly to calculate the coefficients of the spherical harmonics $C_{\ell}$. We calculate the power for each value of $\ell$ from
\begin{equation}
    P = \ell (2\ell + 1)C_{\ell}
\end{equation}
and use it to identify the values of $\ell$ -- and therefore the spatial scales -- that dominate the power spectrum. We plot in the top panel of Figure~\ref{fig:power-spectra} the power contained between $\ell=1$ and $\ell=30$ for LyC radiation in \texttt{M1}, for the same snapshots as those shown in Figure~\ref{fig:skymaps}.  We see features in the spectrum at $\ell=1$ and $\ell=4$. Those maxima are most obvious at $t=3.0$ Myr, which is the example snapshot we have explored previously, as well as at $t=3.5$ Myr. At $t=3.0$ Myr, we have noted in Section~\ref{subsec:los} that the pixel-to-pixel variation of the escape fraction is around its maximum, which may contribute to the strength of the features in the power spectrum. The pixel-to-pixel spread alone does not fully explain the appearance of strong spectral modes: the pixel-to-pixel variation is much stronger at $t=2.5$ Myr than at $t=3.5$ Myr, and yet there are clear features with angular size $\sim45^{\mathrm{o}}$ ($\ell=4$) that are present at $t=3.5$ Myr but absent at $t=2.5$ Myr. 

In the bottom panel of Figure~\ref{fig:power-spectra}, we plot the strength of the power spectrum coefficients for $\ell=1$, $\ell=2$, and $\ell=4$ as a function of time. $C_1$ peaks first, followed by $C_2$ and then $C_4$. The peak for the $\ell=4$ component is almost as strong as the dipole component, $\ell=1$, which indicates that the evolution of the escape fraction is not driven purely by one massive star forming on one side of the cloud, but rather suggests that a larger number of feedback sources contribute to the escape fraction map. The dip in the escape fraction around 2.5 Myr is also reflected in the evolution of $C_1$ ad $C_4$, which both drop sharply to a local minimum at that time. We discuss this further in Section~\ref{subsec:individual stars}. 

\begin{figure*}
    \begin{minipage}{.495\textwidth}
    \includegraphics[width=\linewidth]{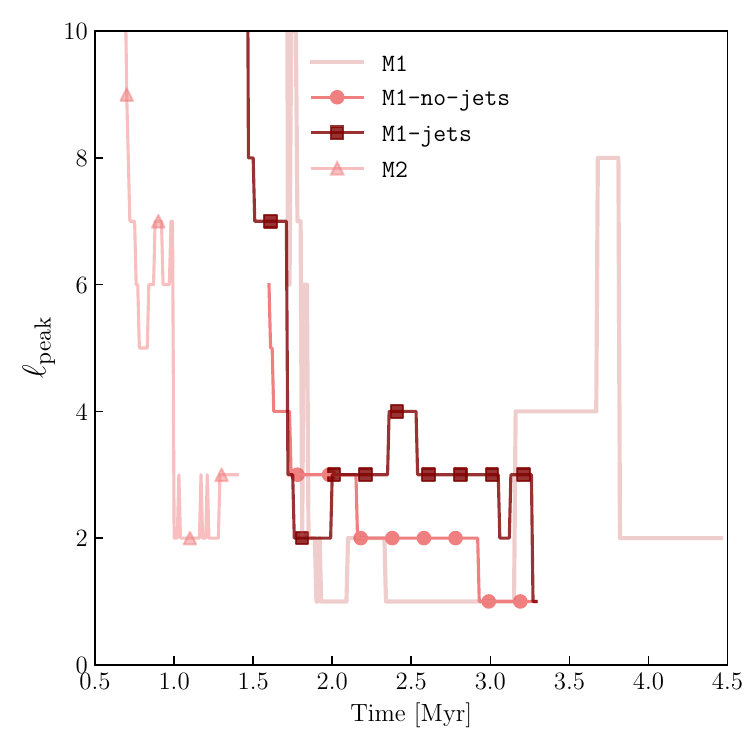}
    \end{minipage}
    \centering
    \begin{minipage}{.495\textwidth}
    \includegraphics[width=\linewidth]{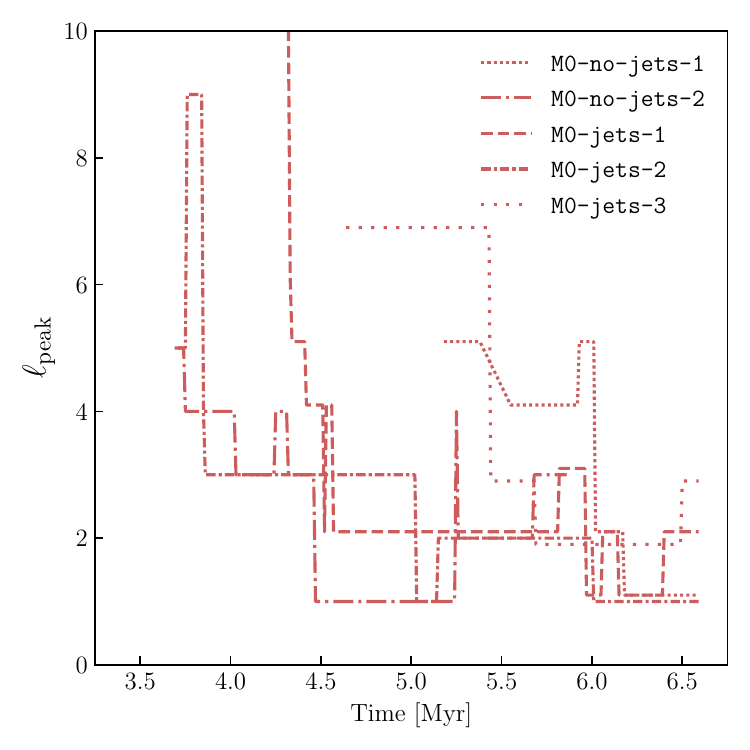}
    \end{minipage}
    \caption{Order $\ell$ at which the power $\ell (2\ell + 1)C_{\ell}$ peaks for LyC radiation as a function of time, for the \texttt{M2} and \texttt{M1} runs (left) and the \texttt{M0} runs (right), as a function of time. Each line type denotes a simulation, and was given a slight vertical offset for readability in the plot on right. At similar times and for the same initial conditions, runs with a larger number of feedback sources have higher $\ell_{\mathrm{peak}}$.}
    \label{fig:lpeak}
\end{figure*}

We plot in Figure~\ref{fig:lpeak} the order $\ell$ at which the power $\ell (2\ell + 1)C_{\ell}$ peaks for LyC radiation as a function of time. At early times and low escape fractions, all runs have a large value of $\ell_{\mathrm{peak}}$, confirming our analysis from the previous sections that radiation starts escaping through small channels. At later times, \texttt{M1} has a strong dipole component while the escape fraction is increasing, as seen in Figure~\ref{fig:power-spectra}. The evolution of the escape fraction in the other runs, however, is not dominated by a dipole component but by higher-order coefficients. This may be due in part to the lower escape fraction reached by those runs, as the dipole component in \texttt{M1} increases with the escape fraction. We however also note that the other runs with the same cloud mass as \texttt{M1}, \texttt{M1-jets} and \texttt{M1-no-jets}, have a larger number of feedback sources, due to the lower mass threshold for winds and radiation. \texttt{M1-jets}, which has the largest number of feedback sources among the three, also shows the highest $\ell_{\mathrm{peak}}$ at late times, when the escape fraction increases rapidly. A larger number of feedback sources may therefore result in more anisotropy in the escape of radiation.

We can distinguish three main phases in the evolution of $\ell_{\mathrm{peak}}$. First, at early times, while the escape fraction is low ($\lesssim$10-20\%), the power spectrum is dominated by higher-order components, which may be indicative of small escape channels like the ones seen in the top left sky map of Figure~\ref{fig:skymaps_M0}. Second, when the escape fraction increases steeply in Figure~\ref{fig:fEsc-time-M0}, between 20\% and 50-55\% escape fractions (and up to 80\% in some cases), $\ell_{\mathrm{peak}}$ is stable. Both \texttt{M0-no-jets-1} and \texttt{M0-no-jets-2} have power spectra dominated by $\ell=1$, suggesting that their evolution is dominated by one massive star or group of massive stars on one side of the cloud. The two simulations with jets but without an early-forming massive star, \texttt{M0-jets-1} and \texttt{M0-jets-3}, have power spectra dominated by $\ell=2$, suggesting contributions from both sides of the cloud simultaneously. \texttt{M0-jets-2}, which has both jets and an early-forming massive star, has $\ell_{\mathrm{peak}} = 3$, which indicates a higher degree of substructure in the escape fraction map.

\begin{figure}
    \centering
    \includegraphics[width=0.9\linewidth, clip=True, trim=1cm 0cm 3cm 0cm]{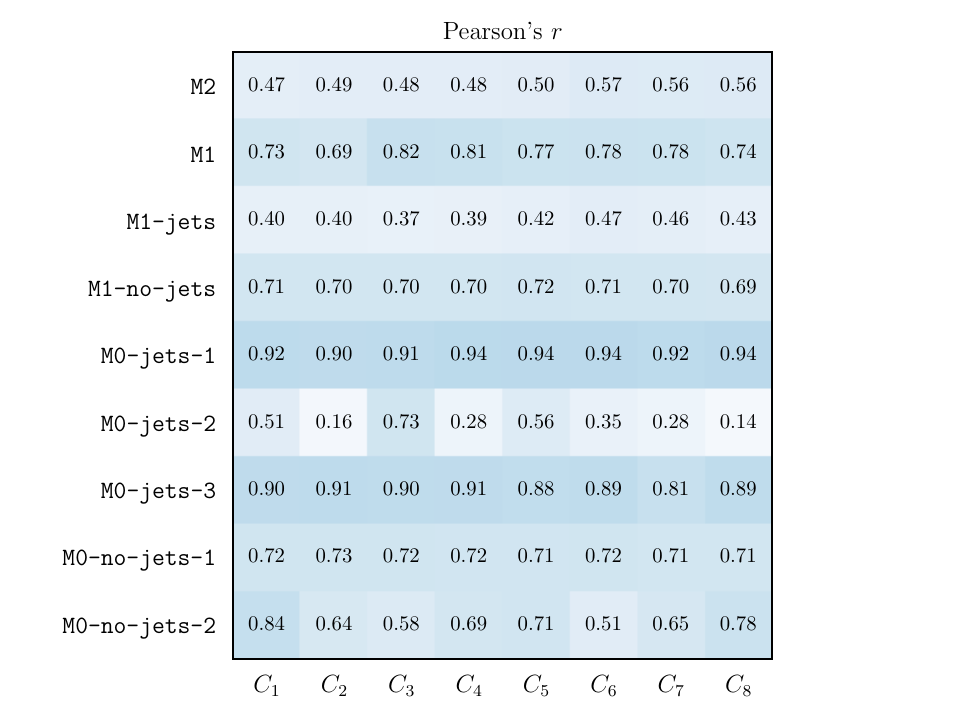}
\caption{Pearson's $r$ correlation coefficient for the gradient in the LyC escape fractions and the $C_\ell$ coefficients, for all runs. Positive values of Pearson's $r$ indicate positive correlations. All correlation coefficients reported in the table are statistically significant, with $p$-values $p < 10^{-5}$.}
\label{fig:pearson}
\end{figure}

Although which scale dominates the power spectrum varies run-to-run, Figure~\ref{fig:power-spectra} suggests that the contributions from several scales ($\ell=1$, $\ell=2$, and $\ell=4$, in that case) may reach their maxima over a short time interval, and that these times coincide with a strong increase in the escape fraction. A way to confirm whether the increase in a given $C_\ell$ reflects an increase in the overall escape fraction is by calculating Pearson's $r$ correlation coefficient between the power spectrum coefficients $C_\ell$ and the gradient in the sky-averaged LyC escape fraction. Correlation coefficients $r>0$ indicate a positive correlation, with values closer to 1 for stronger correlations. We report the $r$ values in Figure~\ref{fig:pearson} for power spectrum coefficients between $\ell=1$ and $\ell=8$. 
All investigated power spectrum coefficients are positively correlated with the escape fraction gradient, with a $p$-value below 10$^{-5}$ indicating that the correlation is statistically significant. This confirms that the anisotropy of the escape fraction, whether it is measured on large or small scales, is largest when the escape fraction is increasing more quickly. This is further consistent with the dips in both $C_1$ and $C_2$, in Figure~\ref{fig:power-spectra}, occurring at the same time as the dips in the global escape fraction in Figure~\ref{fig:fEsc-time-M1}. 

However, the correlation is not as strong for every $C_\ell$ values and for every simulation, as some simulations display strong variation in the correlation coefficients for different value of $\ell$. A notable case is \texttt{M0-jets-2}, for which the strongest correlation is with $\ell=3$, which is also the scale that dominates its power spectrum during the initial strong increase in its escape fraction, between 4.5 and 5 Myr. This may be driven by the early formation of a $\sim60$ M$_{\odot}$ star, which then dominates the subsequent evolution of the simulation. The other run with large differences between the correlations at different scales is \texttt{M0-no-jets-2}, the other run that forms a $\sim60$ M$_{\odot}$ star. In this case, the dipole component is dominant, followed by the $\ell=8$ component. Taken together, those suggest that having one dominant feedback source will result in the correlation being stronger at a specific scale. The scale itself however depends on the other feedback sources present in the cluster, and may be smaller in the presence of more collimated feedback. The other runs with weaker correlations are \texttt{M2} and \texttt{M1-jets}, which are the only runs with escape fraction below $\sim30\%$ by the end of the simulation. In those cases, we attribute the weaker correlation to the fact that those simulations have not yet reached the evolutionary phase during which the escape fractions increases most rapidly.

\subsection{Genus statistic}\label{subsec:genus}

\begin{figure*}
    \centering
    \includegraphics[width=\linewidth]{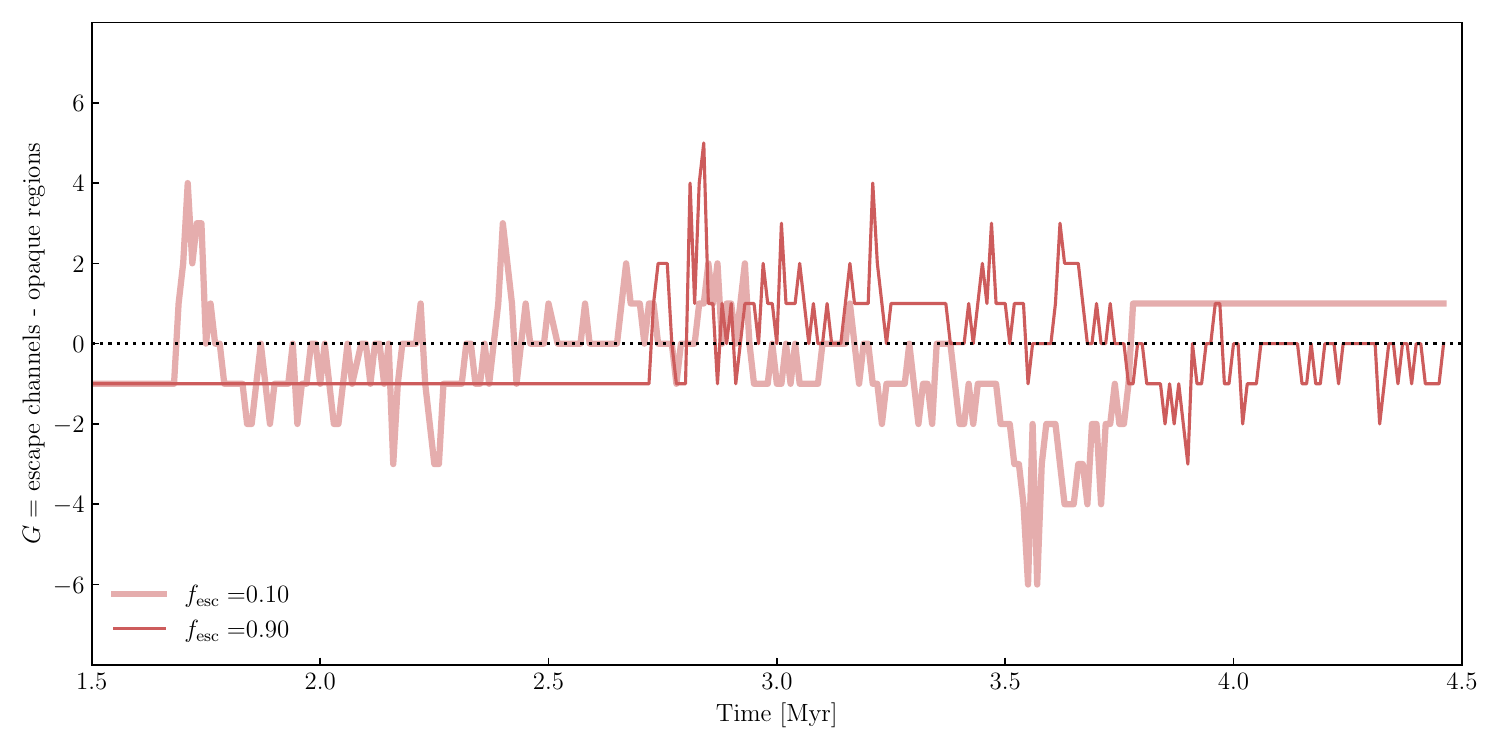}
    \caption{Genus statistic as a function of time for LyC radiation in \texttt{M1}. The genus statistic is calculated over a smoothed \textsc{HEALPix} map with beam full width at half-maximum $3 \sqrt{A_{\mathrm{pixel}}}$. The genus statistic is calculated for threshold values of $f_{\mathrm{esc}}=10\%$ (faint thick line) and  $f_{\mathrm{esc}}=90\%$ (solid thin line). A black dotted line is plotted to guide the eye at $G=0$.}
    \label{fig:genus-M1}
\end{figure*}

The power spectrum discussed above is a two-point statistic and may not, in some cases, be sufficient to distinguish between cases that have different morphologies but similar power spectra. An alternative measure of anisotropy is the genus statistic, which we investigate in this section. The genus statistic measures the difference between the number of holes and the number of isolated regions. In three dimensions, it is used to distinguish between so-called "Swiss cheese" and "clumpy" topologies, i.e. topologies dominated by low-density holes in a dense background medium or by high-density clumps in a low density background. It was first used in cosmology~\citep[e.g.,][]{Gott1986, Melott1989} to study three-dimensional and two-dimensional distributions, and was more recently used to study turbulence in the interstellar medium~\citep[e.g.,][]{Kowal2007, Burkhart2012}.
The genus statistic is calculated as
\begin{equation}
    G = \mathrm{escape \, channels \, - \, opaque \, regions}
\end{equation}
where escape channels are connected regions with an escape fraction above threshold value, while opaque regions are connected regions with an escape fraction below this threshold. A positive value of $G$ means that there are isolated escape channels through a mostly opaque surface, while a negative value of $G$ means that there are isolated opaque "islands" on a mostly transparent surface. 

We calculate the number of escape channels and opaque regions by smoothing the \textsc{HEALPix} maps using a beam full width at half-maximum of $3 \sqrt{A_{\mathrm{pixel}}}$ for a pixel area $A_{\mathrm{pixel}}$, and then counting the number of isolated connected regions above and below the threshold. We already know from our analysis in Section~\ref{subsec:los} a large fraction of all pixels have very low ($\lesssim 5\%$) or very high ($\gtrsim 95\%$) escape fractions, with an even spread over intermediate escape fractions. We therefore repeat our analysis of the genus static twice, with thresholds of $f_{\mathrm{esc}} = 10\%$ and $f_{\mathrm{esc}} = 90\%$. 
The threshold of $f_{\mathrm{esc}} = 10\%$ looks for opaque regions: regions that are almost fully opaque will appear as opaque regions, while all regions where some of the radiation escapes will appear as escape channels. Small values of $G$ correspond to a patchy distribution of opaque regions with large, connected escape channels. High values of $G$ correspond to a large number of (likely smaller) escape channels. The threshold of $f_{\mathrm{esc}} = 90\%$ looks for regions with a lot of radiation escaping: regions with escape fractions below 90\% will appear as opaque regions, while only regions that are almost fully transparent will appear as escape channels. Detecting escape channels for the $f_{\mathrm{esc}} = 10\%$ threshold but not the $f_{\mathrm{esc}} = 90\%$ threshold indicates that those regions have escape fractions between 10\% and 90\%.

In Figure~\ref{fig:genus-M1}, we plot the Genus statistic $G$ as a function of time. We see three main regimes in the evolution of the $G$ statistic for the $f_{\mathrm{esc}} = 10\%$ threshold. Over the first 3 Myr, while the escape fraction is growing, $G$ remains mostly between -2 and 2, with values generally below 0 for the first 2.5 Myr and generally above 0 between 2.5 and 3.0 Myr. The second region is around 3.5 Myr, where $G$ remains negative for about 0.5 Myr. At this time, the escape fraction is already above 90\%; from Figure~\ref{fig:skymaps}, most of the sky is transparent but there are some opaque regions remaining. As the exact number of independent regions changes, $G$ decreases while the regions fragment then increases again as each region is evaporated. The third and last regime is beyond ~3.8 Myr, where $G$ remains at a value of 1 for the rest of the simulation. At that time, there is no region remaining with an escape fraction below 10\%. 
We also identify three regimes for the $f_{\mathrm{esc}} = 90\%$ threshold. Until around 2.7 Myr, when the global escape fraction exceeds ~20\%, $G=-1$, which indicates that there is no escape channel. Between 2.7 and 3.7 Myr, $G$ is mostly above 0, indicating that there are at least two channels from which almost all radiation can escape. At late times, the value of $G$ becomes $\leq 0$. This is due to the fact that regions with escape fraction $< 90\%$ persist to late times, and that small regions (like the ones shown in the bottom row of Figure~\ref{fig:skymaps}) can lead to negative values of $G$ while most of the sky maps are fully transparent to radiation. 

Together, these genus statistics suggest that radiation starts escaping through a small number of transient escape channels, with low to moderate escape fractions. As the simulation progresses, the number of transparent escape channels and denser, more opaque lines of sight both increase, leading to substructure, matching our intuition from the maps. At late times, most of the sky map is transparent to radiation, although islands with non-unity escape fractions persist. 

\begin{figure}
    \centering
    \includegraphics[width=\linewidth]{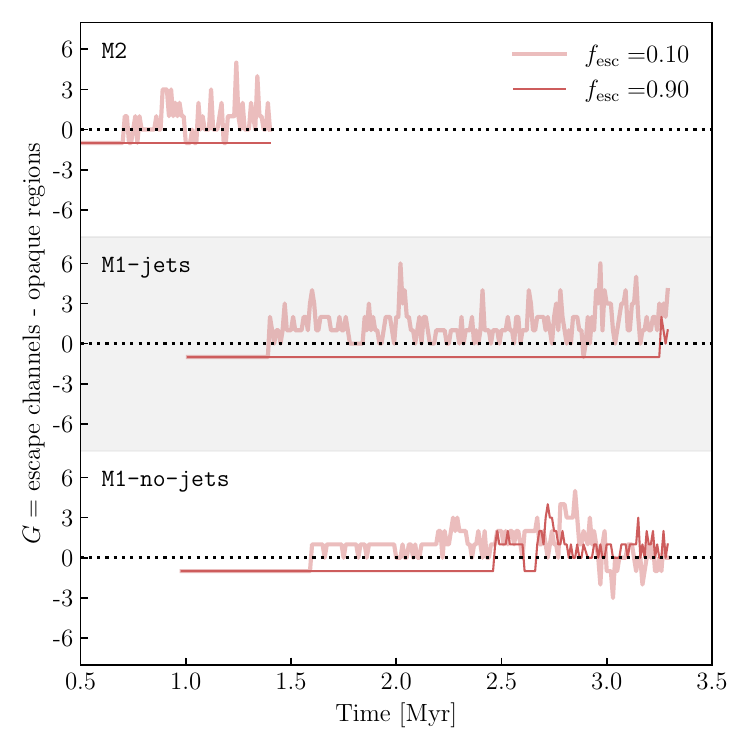}
    \caption{Genus statistic as a function of time for LyC radiation in the more massive cluster runs. The genus statistic is calculated over a smoothed \textsc{HEALPix} map with beam full width at half-maximum $3 \sqrt{A_{\mathrm{pixel}}}$. The genus statistic is calculated for threshold values of $f_{\mathrm{esc}}=10\%$ (faint thick line) and  $f_{\mathrm{esc}}=90\%$ (solid thin line). The alternating white and light grey backgrounds and the dotted black lines at $G=0$ are shown to improve readability.}
    \label{fig:genus-M2-M1}
\end{figure}

\begin{figure}
    \centering
    \includegraphics[width=\linewidth, clip=True, trim=0cm 0cm 0cm 0cm]{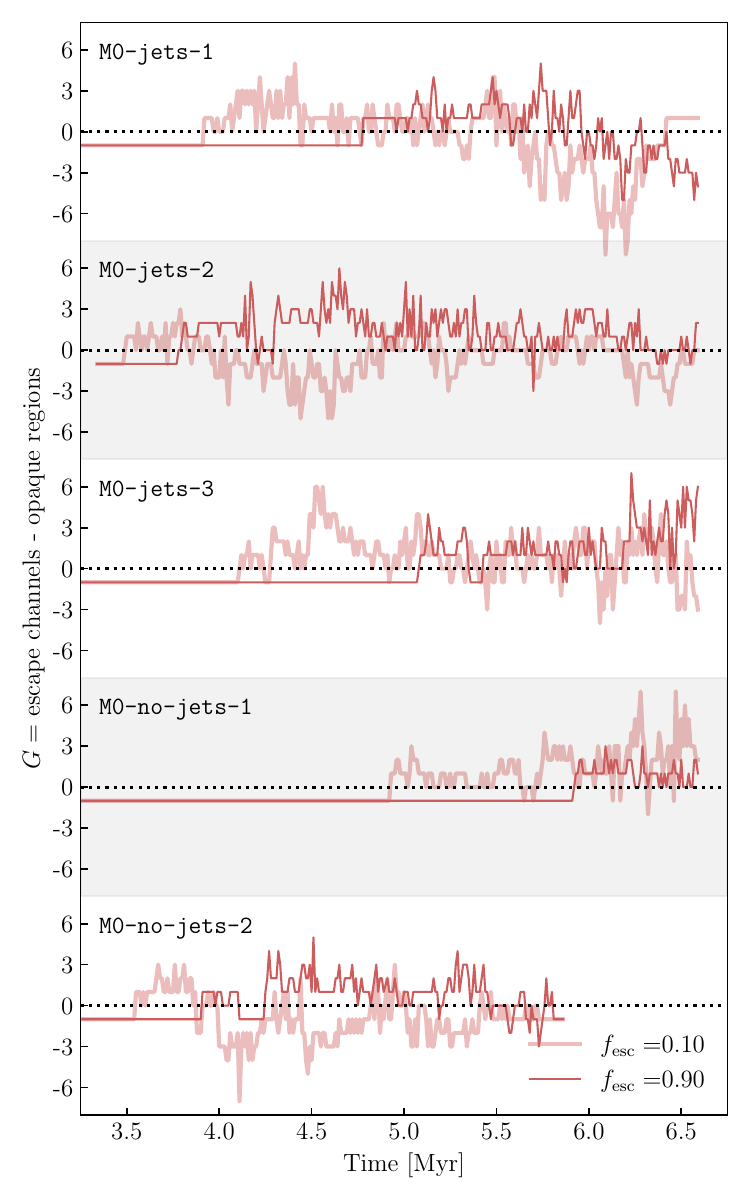}
    \caption{Genus statistic as a function of time for LyC radiation in the \texttt{M0} runs. The genus statistic is calculated over a smoothed \textsc{HEALPix} map with beam full width at half-maximum $3 \sqrt{A_{\mathrm{pixel}}}$. The genus statistic is calculated for threshold values of $f_{\mathrm{esc}}=10\%$ (faint thick line) and  $f_{\mathrm{esc}}=90\%$ (solid thin line). The alternating white and light grey backgrounds and the dotted black lines at $G=0$ are shown to improve readability.}
    \label{fig:genus-M0}
\end{figure}

We repeat this analysis for the other simulations, as shown in Figures~\ref{fig:genus-M2-M1} and~\ref{fig:genus-M0}. \texttt{M1-no-jets}, which uses the same initial conditions as \texttt{M1} but includes a larger number of feedback stars, displays the first two phases of evolution we have identified for \texttt{M1}, with partially transparent escape channels developing first, followed by fully transparent escape channels. It however does not progress enough to reach the regime with isolated opaque regions. \texttt{M1-jets} and \texttt{M2} are in even earlier phases of their evolution. Although they show several channels with escape fractions above $f_{\mathrm{esc}} = 10\%$, $G < 0$ for the $f_{\mathrm{esc}} = 90\%$ threshold, except in the last few snaphots of \texttt{M1-jets}. This can be either explained by the presence of no escape channel above $f_{\mathrm{esc}} = 90\%$, as is likely the case at early times, or by a sufficient number of opaque islands within the escape channels to balance out the numbers.

We therefore turn our attention to the lower mass clouds, which reach high escape fractions. \texttt{M0-no-jets-1}, which is a lower-mass counterpart to \texttt{M1}, displays the same general behaviour as the first two phases of \texttt{M1}. The last phase is missing, but this is consistent with the delayed evolution of \texttt{M0-no-jets-1} and its lower escape fraction by the end of the simulation. 
The two runs with early feedback from massive stars, \texttt{M0-no-jets-2} and \texttt{M0-jets-2}, display similar features in their evolution. In both cases, early positive values of $G$ for the $f_{\mathrm{esc}} =10\%$ threshold are followed by higher positive values of $G$ for the $f_{\mathrm{esc}} =90\%$ threshold. This shows that the escape of radiation starts from a small number (1-4) of mostly opaque escape channels. The number of escape channels increases as they become more transparent; at the same time, the opaque regions become patchier. At late times, the $G$ statistic for the $f_{\mathrm{esc}}=90\%$ threshold decreases and remains around zero.

Runs with jets and without an early-forming massive star evolve differently. $G$ for the $f_{\mathrm{esc}} =10\%$ increases early in the simulation, reaching values as high as 6 -- indicating that there can be as many as 7 channels with escape fractions above 10\%. This phase persists for about 1 Myr, then the number of channels with escape fractions above 90\% increases while the fully opaque regions also become more isolated islands. At later times, patchy regions persist. We note that \texttt{M1-jets} also reaches higher values of $G$ for $f_{\mathrm{esc}} =10\%$ than either \texttt{M1} or \texttt{M1-no-jets}. Taken together, these results suggest that protostellar jets give rise to a larger number of escape channels with low escape fractions than are produced in the absence of jets.

\section{Discussion}\label{sec:discussion}

\subsection{Anisotropic radiation escape}
The fraction of UV radiation that escapes from our simulated young star clusters increases with time, as star formation progresses and is eventually halted by feedback. Combined, the sky maps and the quantitative measures of anisotropy that we explored in Section~\ref{sec:results} show that radiation does not  escape isotropically from the cluster-forming region, in any simulated cluster-forming region. The large spread in feedback budgets in our simulations -- due to the inclusion or not of protostellar jets, the differences in mass threshold for wind and radiative feedback, and the stochasticity of star formation -- further allow us to compare the contributions of different sources of feedback to anisotropy.

When one massive star dominates the feedback budget -- whether because it is the first one to form, or because there are not other significant sources of feedback -- the evolution of the escape fraction is driven by the expansion of one main escape channel. The power spectrum coefficients associated with the largest angular scales ($\ell=~1,~2,~3$) rapidly become dominant in these runs, while the other runs with the same initial conditions keep larger $\ell_{\mathrm{peak}}$ values, even at late times. The correlation between the power spectrum coefficients and the gradient of the escape fraction is also weaker in \texttt{M0-jets-2} and, to a lesser extend, in \texttt{M0-no-jets-2}, both of which form a $\sim60$~M$_{\odot}$ star early in the simulation. Those simulations also display an earlier drop in the genus value for $f_{\mathrm{esc}} =10\%$. This indicates that the transition from isolated escape channels in an opaque background to isolated opaque islands in a transparent background occur earlier when a massive star forms early.  

Protostellar jets further reinforce the small-scale anisotropy, leading to variations in the escape fraction per solid angle that persist for longer, stronger higher-order terms in the power spectrum, and larger values of the genus statistic. The two runs with jets that reach high escape fractions, \texttt{M0-jets-1} and \texttt{M0-jets-3}, display the strongest correlations between their power spectrum coefficients $C_{\ell}$ and gradients in the escape fraction, suggesting that contributions from all the investigated angular scales play a role in setting the sky-averaged escape fraction. \texttt{M1-jets} also has a higher $\ell_{\mathrm{peak}}$ and larger values of $G$ than its counterparts without jets. 

Across all the simulations, we find the escape fraction is highly anisotropic while it is increasing, during the cluster formation process. At early times, there are a few isolated escape channels, with low escape fractions. The escape fraction within these channels increases as star formation continues and feedback acts on the gas, also resulting in the growth in size of the escape channels. At late times, as the clusters approach full gas expulsion, there remain isolated optically-thick regions that persist after star formation has ended. Although the analysis presented in Sections~\ref{subsec:anisotropy}, \ref{subsec:power_spectrum}, and~\ref{subsec:genus} has used only the LyC escape fraction, the similarities between the FUV and LyC escape fraction distributions, discussed in Sections~\ref{subsec:m1-example}, \ref{subsec:jets}, and~\ref{subsec:los} suggest that the FUV escape fraction evolves similarly.

\subsection{Comparison to previous simulations}\label{subsec:individual stars}

Most previous work deriving escape fractions from simulated cluster-forming regions has relied on simulations with sub-grid stellar populations, with each sink particle within the simulations representing $\gtrsim10^2-10^3$~M$_{\odot}$ of stars~\citep[e.g.,][]{Howard2017, Kim2019, Kimm2022, Menon2025}. The number of radiation sources in those simulations is therefore much smaller than that considered here, despite the larger GMC mass modelled in those studies. \citet{Howard2017} and \citet{Kimm2022} sample the IMF within their sink particles, retaining sink-to-sink variations in the ratio of FUV and LyC radiation. \citet{Kim2019} and \citet{Menon2025} further assume that each sink represented a well-sampled stellar population. The use of a single sink particle to represent an entire stellar population reduces spatial variations in the radiation field, as the sources differ only in the amount of radiation they emit, not in their spectrum. In contrast, our simulations include source-dependent FUV and LyC average photon energies, as well as a source-dependent neutral hydrogen opacity for the LyC radiation.

Another common assumption made by previous studies in their analysis is the use of the centre of light as the source of all radiation when calculating the fraction of radiation that escapes through a given surface~\citep[e.g.,][]{Howard2018a, Menon2025}. In this case, the calculated fluxes do not correspond to the fluxes that drove the evolution of the gas in the simulation, since the radiation field used to evolve the gas did include multiple, spatially-distinct sources. Accounting correctly for the position of individual massive stars in the escape fraction calculation can prove critical when massive stars are located off-centre in the cluster-forming region, as discussed in Section~\ref{subsec:geo_correction}. The escape fraction in the outskirts of the opaque region is underestimated when sampling rays uniformly over the domain-centered sphere rather than over the source-centered spheres. The effects of ray-tracing from individual sources rather than from the centre of light is even stronger: the escape fraction in the same region increases by a factor $>10$ when using individual massive stars as sources of radiation. 

\begin{figure}
    \centering
    \includegraphics[width=\linewidth]{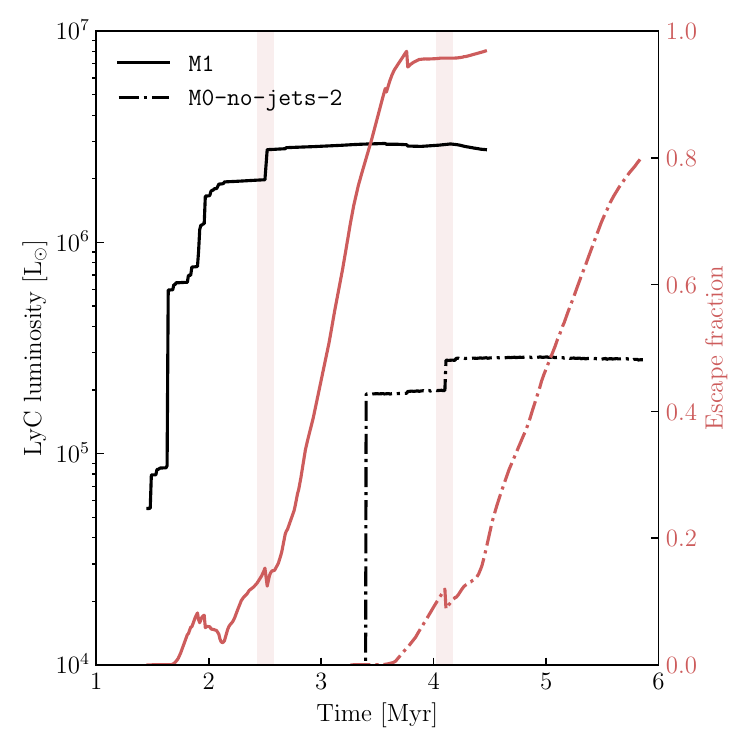}
    \caption{LyC escape fraction (red) and luminosity (black) for \texttt{M1} and \texttt{M0-no-jets-2}. The escape fraction decreases when the luminosity increases due to the formation of a new massive star. The red shaded regions, which are centered on the massive star's formation time, highlight this behaviour for both simulations shown in this plot.}
    \label{fig:lum-fEsc-time}
\end{figure}

We further note that the non-monotonicity of the increase of the escape fraction is stronger when assuming that radiation comes from the centre of light, as shown in Figure~\ref{fig:fEsc-time-M1}. We expect that the escape fraction derived in previous studies would increase more smoothly, and may be overall higher, if individual sources (stars or stellar population sinks) were considered in the analysis.
Additionally, much of the remaining non-monotonic increase of the escape fractions when using individual sources can be directly attributed to the formation of massive stars, as illustrated in Figure~\ref{fig:lum-fEsc-time}. When a new massive star forms in the simulation, the FUV and LyC luminosities increase; because the newly-formed star is located within dense, optically-thick gas when it forms, the radiation it produces does not escape and the escape fraction for the cluster decreases.  

Beyond the post-processing methods used to derive escape fractions, another important difference between the work presented here and previous studies is the forms of feedback implemented in the simulations. The studies discussed above do not include any mechanical feedback from winds or protostellar jets. Although radiative feedback is likely dominant in massive and dense clusters~\citep[see, e.g., the discussion in][]{Krumholz2019}, the combination of different feedback mechanisms may be non-linear: wind feedback can change the morphology of H~\textsc{ii} regions~\citep[e.g.,][]{Dale2014} and subsequently the escape fraction. Additionally, for clusters typical of star-forming regions in the Milky Way, protostellar jet feedback also plays an important role in altering the gas morphology~\citep{Javier2026} and, as we have seen in the analysis above, the escape fraction.

\subsection{Implications for observations}
Observational studies derive a very large range of escape fractions, with average values ranging from $\sim$9\%~\citep{Teh2023} to $\sim$80\%~\citep{Scheuermann2026}. Several effects could at least partly explain this discrepancy, such as differences in the cluster samples used, in the stellar libraries used to estimate the ionising flux, or even in the estimation method itself. Physical effects, such as the clusters' evolutionary stage and stochasticity in massive star formation, could also be at play. It is however difficult to disentangle physical effects from those arising from the methodology.
We find very anisotropic escape fractions in our simulations, especially for global escape fractions $\lesssim50\%$. If observed cluster-forming regions display the same anisotropy, then the direction from which they are observed can significantly change the derived escape fraction. 
There are several regions for which no accurate escape fraction estimate can be made, because the H${\alpha}$ flux from the gas is larger than the flux from the stars~\citep[e.g.,][]{Scheuermann2026}. This apparent discrepancy could be explained in part by the large degree of anisotropy of the escaping radiation. Other potentially relevant effects are
the incompleteness of the stellar sources in the survey (if, e.g., massive stars within the region are still partly embedded), the analysis using IMF averaged values for clusters that do not fully sample the IMF, and the analysis overlooking the contributions to the ionised gas budget of shock heating and other sources of hot gas. 

A direct comparison to the observations, including the identification of which physical processes dominate the observed emission, will require more complex post-processing of the radiation. Ly$\alpha$ is often used as an observational tracer of LyC emission from H~\textsc{ii} regions~\citep[e.g.,][]{Verhamme2015, Steidel2018, Flury2022, Goovaerts2026}. Even in ionisation equilibrium, however, Ly$\alpha$ emission may not trace LyC emission directly due to scattering effects~\citep[e.g,][]{AlmadaMonter2024, AlmadaMonter2026}. 
Emission-line flux ratios of oxygen and magnesium are also used as tracers of LyC escape~\citep[e.g.,][]{Izotov2016, Alaina2018, Chisholm2020, Flury2022,Chang2024}. An alternative approach is to measure the UV slope of the observed radiation: because nebular emission is redder than the emission from the stars, the UV slope is shallower when the escape fraction is low~\citep[e.g.,][]{Raiter2010, Zackrisson2013}. In future work, we will obtain different observational tracers of LyC by post-processing our simulations with a full wavelength-dependent radiative transfer model with scattering and nebular emission, to verify which observational tracers best trace the LyC escape.

\subsection{Caveats and future improvements to the simulation model}
One key source of radiative feedback that is ignored in the present study is massive interacting binaries. Mass transfer in binaries increases the amount of ionising radiation~\citep{Goetberg2017, Goetberg2020} from a stellar population, and is therefore expected to increase the escape fraction. Although some previous studies have used spectra from the binary spectral synthesis code BPASS when deriving escape fractions~\citep{Ma2016, Kimm2019} at cluster scale or larger, they have done so by assuming that their stellar populations were fully sampled. This assumption is unlikely to be correct for all but the most massive young star clusters, as significant variations due to stochastic sampling of the binary orbital parameter distributions are expected for $\lesssim10^6$~M$_{\odot}$~\citep{Stanway2023}. As \textsc{Torch} now has the ability to model binary stellar evolution~\citep{Cournoyer-Cloutier2025}, we can address the role played by binary evolution in setting the escape fraction of young star clusters in future work. An additional possible improvement would be the addition of a He-ionising and a He~\textsc{i}-ionising radiation band, as in~\citet{Kimm2022}, which may be especially important in the presence of strong He~\textsc{i} radiation from the binaries. 

Extending the surface gravity--temperature space covered by the stellar atmosphere models~\citep[for example with the \textsc{Bstar} models,][]{Lanz2007} and calculating the FUV photon energies directly from the spectra rather than from a blackbody curve will improve the treatment of the early B-type stars. Those stars provide a large fraction of the clusters' radiation budget. Another crucial improvement will be allowing for the metallicity of the clusters to be varied within the simulation, rather than only post-processing~\citep[as done in][]{Wu2026}. Updating the treatment of metallicity will change the UV radiation budget, due to the effects of metallicity on stellar structure and evolution, but also the opacity of the gas and the dust-to-gas ratio. This will allow us to build upon the analysis of~\citet{Wu2026} by analysing low-metallicity clusters with their self-consistent gas environment.

\section{Summary}\label{sec:summary}
We use \textsc{Torch} simulations of star cluster formation originally presented in~\citet{Cournoyer-Cloutier2024b} and~\citet{Appel2026} to investigate the time and spatial variation of the FUV (5.6--13.6~eV) and LyC ($> 13.6$~eV) escape fraction from young star clusters in the local Universe. We analyse a sample of simulations with and without protostellar jets taken from~\citet{Cournoyer-Cloutier2024b} and~\citet{Appel2026}. The simulations all include FUV and LyC radiation from individual massive stars. We use a ray-tracing algorithm to derive neutral gas and dust optical depths for each star--line of sight pair, to calculate local and global escape fractions. Our ray-tracing algorithm allows us to account for the impact on the escape fraction of the actual positions of individual sources.

We find that the escape fractions generally increase with time, with temporary drops in the escape fraction when a massive star forms in an optically thick region. At early times, radiation escapes through isolated channels; meanwhile, at late times radiation escapes through most of the sky and there remain isolated opaque regions. Using several different measures of anisotropy, we find highly anisotropic radiation escape from our simulated young clusters. There is a strong dipole component when the feedback budget is dominated by one source, while smaller-scale anisotropy arises from multiple sources of feedback. Protostellar jets tend to increase the amount of small-scale anisotropy. The early formation of a massive star gives rise to one dominant escape channel in low-mass clusters. Until the cluster reaches a high escape fraction, approaching unity, the variation in escape fraction between lines of sight is very large.
Our results support the idea that the observed scatter in escape fractions can arise from genuine variations in the clusters' feedback budget and as well as from anisotropy in the radiation escape. 

\section*{Acknowledgements}

C.C.-C. is supported by a Postdoctoral Fellowship from the Natural Sciences and Engineering Research Council of Canada (NSERC). S.M.A. is supported by a National Science Foundation (NSF) Astronomy \& Astrophysics Postdoctoral Fellowship, which is supported by the NSF under Award No. AST24-01740. S.-J.C. acknowledges support from the ERC synergy grant 101166930 - RECAP. S.A.M. acknowledges support from the Royal Society through grant number URF$\backslash$R1$\backslash$251793.

This research was enabled in part by support provided by Compute Ontario
(https://www.computeontario.ca/) and the Digital Research Alliance of Canada (alliancecan.ca) via the research allocation FT~\#3726: Star Cluster Formation and Assembly.
This work made use of the star cluster formation framework \textsc{Torch}~\footnote{\url{github.com/torch-sf/torch}}. Some of the results in this paper have been derived using the \textsc{healpy}~\citep{healpy} and \textsc{HEALPix}~\citep{healpix} packages. The analysis and plotting routines also made use of \textsc{matplotlib}~\citep{matplotlib}, \textsc{numpy}~\citep{numpy}, \textsc{scipy}~\citep{scipy} and \textsc{yt}~\citep{yt}. The software used in this work was developed in part by the DOE NNSA- and DOE Office of Science-supported Flash Center for Computational Science at the University of Chicago and the University of Rochester. The authors used inline suggestions from GitHub Copilot in VS Code during the development of the analysis routines; all inline suggestions were reviewed and verified by the authors.

C.C.-C. and S.-J.C. are grateful for the hospitality of the Max Planck Society at the Tagungsstätte Schloss Ringberg, which hosted the \textit{Computational Galaxy Formation 2026} workshop which nourished the development of this work. The authors thank Shyam Menon and Brooke Polak for useful discussions about ray-tracing and fluxes in FLASH.

\section*{Data Availability}
No new data was generated over the course of this study. The simulation data from~\citet{Cournoyer-Cloutier2024b} is available upon reasonable request to the corresponding author. The simulation data from~\citet{Appel2026}, along with movies of the simulations, can be accessed at the following DOI: \url{10.5531/sd.astro.10}, hosted by the American Museum of Natural History~\citep{Appel2025}. The simulations analysed in this work were conducted with \textsc{Torch}, using respectively versions of \textsc{Torch} with binaries\footnote{\url{https://github.com/torch-sf/torch/releases/tag/binaries-v2.0}} and with protostellar jets\footnote{\url{https://github.com/torch-sf/torch/releases/tag/jets-v1.0}}. 
The ray-tracing algorithm and the script to calculate the genus statistic are available at \textbf{[a repository to which the final version of the analysis scripts will be uploaded prior to publication]}. 
 



\bibliographystyle{mnras}
\bibliography{bibliography} 







\bsp	
\label{lastpage}
\end{document}